\documentclass[twocolumn,aps,prb,superscriptaddress]{revtex4-2}

\ifdefined\pdfminorversion
\fi

\usepackage{graphicx}
\usepackage{amsmath}
\usepackage{mathtools}

\newcommand{\Var}[1]{\mathrm{Var}(#1)}

\newcommand{\SicDensity}{(4.15^{+0.16}_{-0.56})\times10^{10}}
\newcommand{\SicYield}{0.415^{+0.016}_{-0.056}}
\newcommand{\SicChiReduced}{0.17}

\newcommand{\WDoneDensity}{(3.7^{+2.8}_{-1.5})\times10^{11}}
\newcommand{\YDoneDensity}{(1.8^{+\infty}_{-1.3})\times10^{13}}

\begin{document}

\title{Counting Quantum Emitters by Spatial Number and Brightness Analysis}

\author{Alex H. Rubin}
\affiliation{Department of Electrical and Computer Engineering, University of California, Davis, Davis, CA 95616, USA}
\affiliation{Department of Physics and Astronomy, University of California, Davis, Davis, CA 95616, USA}

\author{Pranta Saha}
\affiliation{Department of Electrical and Computer Engineering, University of California, Davis, Davis, CA 95616, USA}

\author{Nathan R. Gonzalez}
\affiliation{Department of Electrical and Computer Engineering, University of California, Davis, Davis, CA 95616, USA}
\affiliation{Department of Physics and Astronomy, University of California, Davis, Davis, CA 95616, USA}

\author{Liam Hofmann}
\affiliation{Department of Electrical and Computer Engineering, University of California, Davis, Davis, CA 95616, USA}
\affiliation{Department of Physics and Astronomy, University of California, Davis, Davis, CA 95616, USA}

\author{Amith Varambally}
\affiliation{Department of Physics, California Institute of Technology, Pasadena, CA 91125, USA}

\author{Ahaan Shetty}
\affiliation{Department of Physics, California Institute of Technology, Pasadena, CA 91125, USA}

\author{Clemens Todt}
\affiliation{QZabre AG, 8050 Z\"urich, Switzerland}

\author{Scott Dhuey}
\affiliation{The Molecular Foundry, Lawrence Berkeley National Laboratory, Berkeley, CA 94720, USA}

\author{Gabriel Puebla-Hellmann}
\affiliation{QZabre AG, 8050 Z\"urich, Switzerland}

\author{Zhipan Wang}
\affiliation{Department of Physics, Harvard University, Cambridge, MA 02138, USA}

\author{Norman Y. Yao}
\affiliation{Department of Physics, Harvard University, Cambridge, MA 02138, USA}

\author{Marina Radulaski}
\affiliation{Department of Electrical and Computer Engineering, University of California, Davis, Davis, CA 95616, USA}

\date{\today}

\begin{abstract}
    Determining the number of quantum emitters in an ensemble is essential for optimizing fabrication processes and for ensemble-based quantum technologies, yet existing approaches either fail beyond a few emitters or require external calibration.
    Inspired by Number and Brightness (N\&B) analysis in fluorescence microscopy, we introduce spatial N\&B (sN\&B) to estimate the number of solid-state quantum emitters without an absolute single-emitter brightness reference.
    Whereas traditional N\&B counts luminescent particles from temporal fluctuations, sN\&B uses the random variation in emitter number among many nominally identical ensembles.
    Assuming Poisson-distributed emitter counts, the mean and variance of ensemble brightness provide an estimate of mean occupancy from a photoluminescence dataset alone.
    We derive the effects of emitter brightness variation and instrumental noise, providing a practical framework for implementing sN\&B.
    We explore sN\&B in three types of color center devices: low-occupancy diamond nanopillars, moderate-occupancy silicon carbide nanopillars and high-occupancy diamond anvil cells.
    First, we benchmark sN\&B against optically detected magnetic resonance emitter counts in low-occupancy nitrogen-vacancy (NV) ensembles in commercial diamond nanopillars developed for quantum sensing.
    We then apply sN\&B to NV ensembles in 4H silicon carbide nanopillars fabricated to investigate light extraction.
    The approach allows us to estimate NV density and formation yield for ensembles of tens to hundreds of emitters, in previously unstudied types of samples.
    Finally, we investigate extension to optically defined NV ensembles on flat diamond anvil surfaces prepared for diamond-anvil-cell experiments.
    Together, these studies identify the conditions under which sN\&B gives reliable emitter counts in nanostructures and on unpatterned substrates.
\end{abstract}

\maketitle

\section{Introduction}

Solid-state quantum emitters are a cornerstone of emerging quantum technologies, serving as single-photon sources, spin qubits, and nanoscale sensors of magnetic field, temperature, and strain~\cite{aharonovich2016solid, majety2022quantum, simmons2024scalable, schirhagl2014nitrogen}.
In each of these applications, knowledge of the emitter density is essential: for quantum sensing with spin ensembles, both the achievable sensitivity and the spin coherence time depend on emitter concentration~\cite{Barry2020}; for single-photon and qubit applications, fabrication yield of emitters determines whether a device is useful at all.
Yet the processes that generate solid-state emitters (ion implantation, electron irradiation, CVD growth, annealing) are inherently stochastic, and quantifying emitter yield remains a persistent challenge.

For small ensembles, second-order photon correlation measurements ($g^{(2)}$) can directly count the number of emitters~\cite{Hui2009,PhysRevA.109.023723,Pezzagna_2010}, but the technique becomes unreliable beyond a few emitters as the antibunching signal diminishes as 1/$N$ and is quickly buried in noise.
This range can be extended modestly in practice by multi-stage correlation setups or the use of photon-number-resolving detectors, in either case requiring an accompanying statistical model of greater complexity~\cite{Li:22,Li2023,10.1039/c0cp00363h}.
Denser ensembles can be estimated with calibrated photoluminescence brightness, though this requires an independently measured single-emitter reference and assumes uniform collection efficiency across the ensemble~\cite{Breitweiser2020,Narun2022}.
Spin dephasing ($T_2$) can also quantify dense ensembles of emitters, but this requires quantitative knowledge of the spin-spin coupling~\cite{Barry2020} and does not apply to emitters that lack a suitable ground-state electron spin, such as the G center in silicon~\cite{Cache2025}.

Number and Brightness (N\&B) analysis, developed in biological microscopy to quantify the concentration of fluorescence-labeled molecules within living cells, takes a different approach~\cite{Digman2008, dalal2008}.
As molecules diffuse in and out of a confocal excitation volume, the number present fluctuates according to Poisson statistics, and the mean and variance of the fluorescence intensity together yield both the average molecule number and the single-molecule brightness, with no external reference and minimal assumptions about the specific fluorophore.
Spatial intensity distribution analysis (SpIDA) obtains similar information from fluctuations across an image, fitting the full intensity distribution to a model of Poisson-distributed particles~\cite{Godin2011}.

Here we adapt the mean-and-variance estimator of N\&B to solid-state quantum emitters, an approach we call spatial N\&B (sN\&B).
Unlike fluorophores in liquid solution, solid-state emitters do not diffuse in and out of the confocal volume.
We model approximately independent emitter formation at a common rate as producing Poisson-distributed counts across nominally identical spatial areas. Under this assumption, fabrication randomness supplies the statistical signal that N\&B requires.
By measuring the fluorescence intensity of many such regions and analyzing the mean and variance, sN\&B estimates the absolute emitter density.
The approach is applicable to a broad class of solid-state emitters satisfying the assumptions outlined below, including color centers in bulk semiconductors, defects in 2D materials, and rare-earth ions in crystals.
The ensembles may be defined by physical structures such as nanopillars, or simply by the focal spot of the excitation laser on unpatterned material.
The main practical requirement is that the brightness observable be free of background from emitters outside the counted population, such as other defect species (Secs.~\ref{sec:sic-results} and \ref{sec:anvil-results}, Appendix~\ref{app:snspd-fail}).

We examine sN\&B in samples developed for three distinct applications: commercial diamond nanopillars developed for quantum sensing, 4H silicon carbide (SiC) nanopillars fabricated to investigate NV light extraction, and NV ensembles implanted in the flat culets of diamond anvils for diamond-anvil-cell experiments.
These samples allow us to assess emitter counting across two host materials, different occupancy regimes, and ensembles defined either by fabricated structures or by the optical probe.

The remainder of the paper is structured as follows.
Sec.~\ref{sec:snb} derives the sN\&B estimator and its corrections.
Sec.~\ref{sec:results} tests the method on diamond nanopillars, using independent counts from optically detected magnetic resonance (ODMR) as a benchmark at low occupancy.
sN\&B is then applied to SiC nanopillars containing tens to hundreds of NV centers (a regime where no direct count is possible) to estimate the NV formation yield.
We also investigate its extension to optically defined ensembles on flat substrates, using implanted diamond anvil surfaces.
Experimental details for these samples are collected in Sec.~\ref{sec:methods}, and the results are summarized and discussed in Sec.~\ref{sec:discussion}.

\begin{figure}
    \centering
    \includegraphics[width=\linewidth]{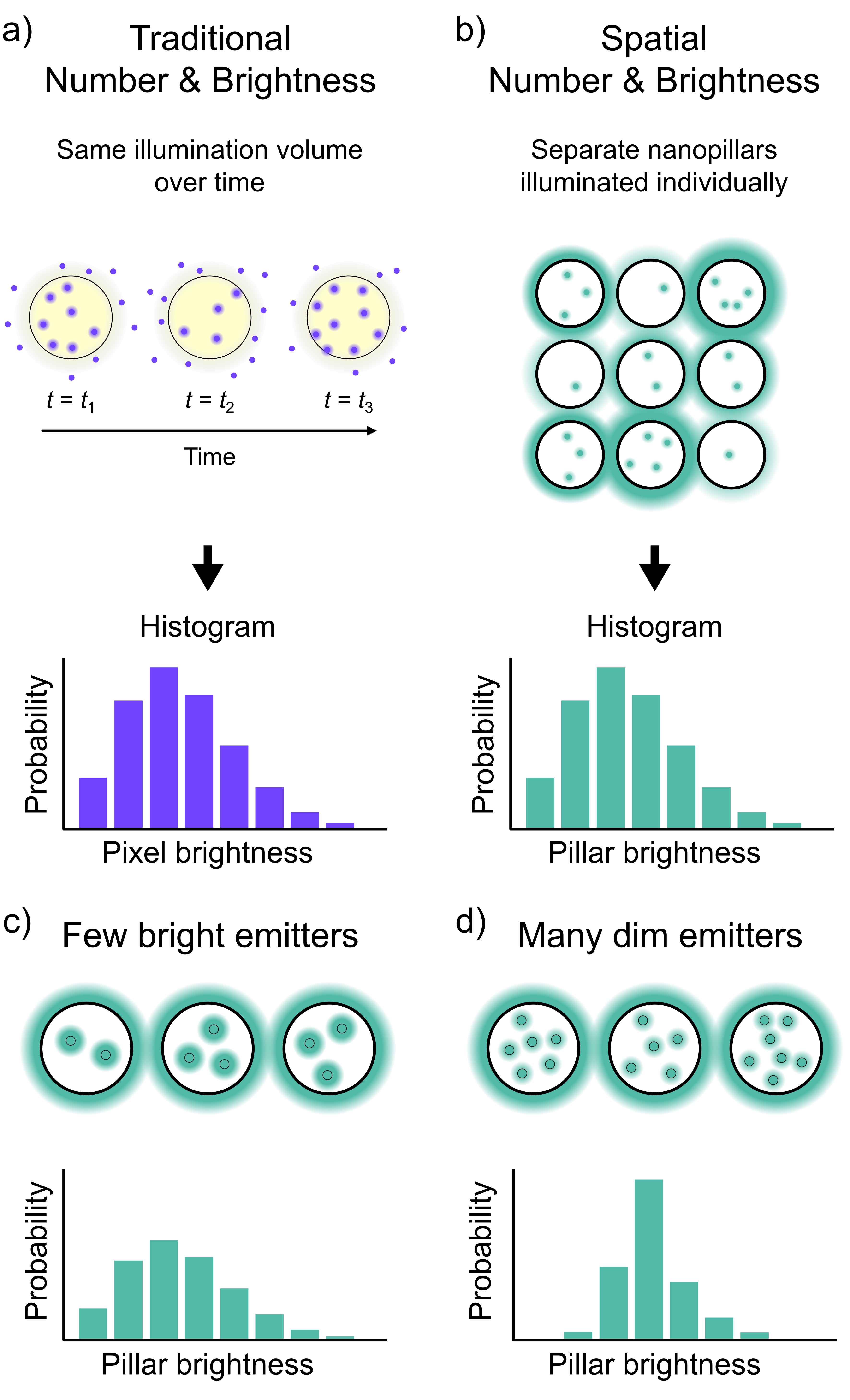}
    \caption{
        Traditional Number \& Brightness and how it is adapted to counting solid-state emitters.
        \textbf{(a)} Traditional N\&B: fluorescent molecules diffuse in and out of a confocal
        illumination volume (yellow disk) at random, causing the overall fluorescence brightness to fluctuate
        over time.
        \textbf{(b)} Spatial N\&B: the number of color centers in a nanopillar varies
        from pillar to pillar at random, causing the overall fluorescence brightness of each
        pillar to vary.
        \textbf{(c,d)} N\&B distinguishes between a few bright emitters and many dim emitters
        even if the overall mean brightness ($\mu$) is the same, because the smaller
        Poisson fluctuation of a large number of emitters leads to a narrower distribution
        of brightnesses. This enables calibration-free counting of emitters.
    }
    \label{fig:one}
\end{figure}

\begin{figure*}
    \centering
    \includegraphics[width=\textwidth]{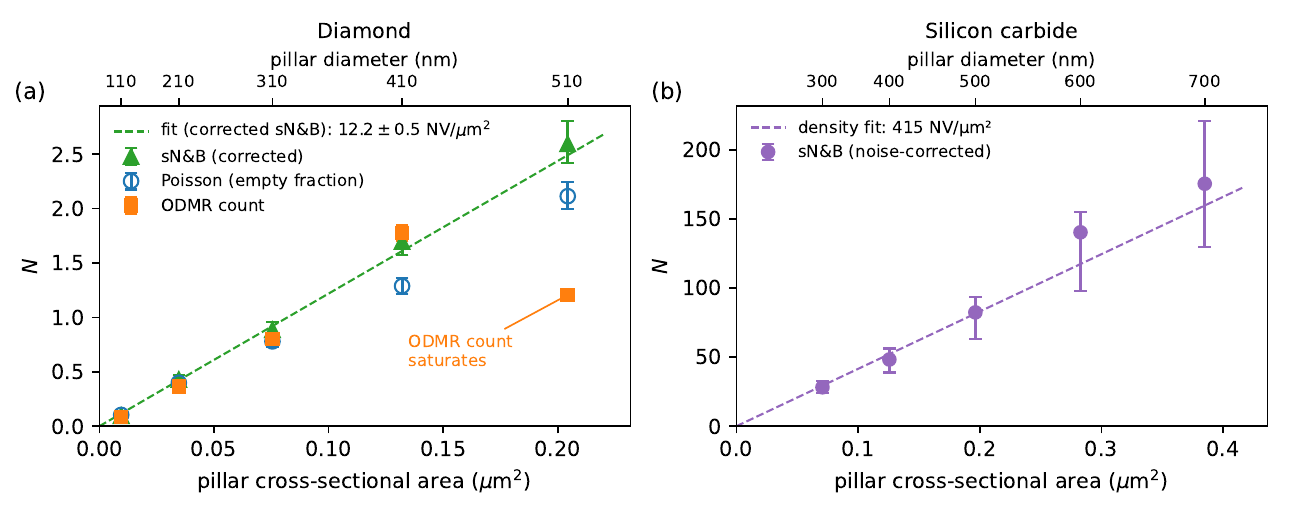}
    \caption{Mean NV number per pillar versus pillar cross-sectional area.
    \textbf{(a)} Diamond nanopillar arrays (110--510~nm diameter).
    Three estimators are shown for each array: the CV$_b$-corrected sN\&B
    estimate, the Poisson estimate from the fraction of empty pillars, and the direct
    ODMR count. The sN\&B and ODMR mean-count intervals are bootstrap 16/84
    percentiles; empty-fraction intervals are transformed binomial standard errors.
    The dashed line is a through-origin fit to the CV$_b$-corrected sN\&B points,
    corresponding to a detected areal density of $\rho = (12.2 \pm 0.5)$~NV/$\mu$m$^2$
    (reduced chi-squared $\chi^2_\nu = 0.69$, defined in the text).
    The three estimators agree at low occupancy.
    At 410~nm diameter the empty-fraction estimate falls below the other two, where dim
    emitters below the ODMR gate inflate the apparent empty fraction, and at 510~nm
    diameter the direct count collapses outright, consistent with the confocal spot
    interrogating only a single in-focus NV per pillar; both departures are discussed in
    the text.
    \textbf{(b)} 4H-SiC nanopillar arrays (300--700~nm diameter): one apparent
    count per diameter after detector and realignment-noise correction, without
    brightness-heterogeneity correction. Nominal 68\% basic-bootstrap intervals
    retain shared calibration uncertainty (Appendix~\ref{app:sic-noise}).
    The dashed line is a provisional common-density fit,
    $\rho=\SicDensity$~cm$^{-2}$ for the $hk$ configuration
    ($\chi^2_\nu=\SicChiReduced$, four degrees of freedom).}
    \label{fig:two}
\end{figure*}

\section{Spatial Number \& Brightness Analysis}
\label{sec:snb}

Consider a collection of independent ensembles of optical emitters which are nominally
identical except for stochastic variation in the number of emitters per ensemble.
This is a common situation for emitters formed by standard nanofabrication
techniques such as ion implantation.
To start, assume that all emitters have identical apparent brightness $b$, so the total
photoluminescence intensity collected from a given ensemble is
\begin{equation}
    I = N b,
\end{equation}
where $N$ is the number of emitters in the ensemble.

We assume that $N$ is Poisson-distributed, motivated by approximately independent
formation events at a homogeneous rate. Stochasticity and discreteness alone do
not establish this distribution. Appendix~\ref{app:multiplicity} examines how
multiple-defect formation per implanted ion can violate this assumption.
We also assume additive emitter brightness,
independent of occupancy, and a target-specific signal with its background removed.
Therefore the mean number of emitters per ensemble obeys
$\lambda \coloneqq \langle N \rangle = \Var{N}$.
The mean and variance of the ensemble brightness are then
\begin{align}
    \langle I \rangle &= \lambda b, \label{avgI_simple} \\
    \Var{I} &= \lambda b^2, \label{varI_simple}
\end{align}
where \eqref{varI_simple} follows directly from the Poisson identity $\Var{N} = \lambda$.
Forming the ratio of these two quantities yields the core estimator, which we denote
$N_\mathrm{sN\&B}$:
\begin{equation}
    N_\mathrm{sN\&B} \coloneqq \frac{\langle I \rangle^2}{\Var{I}} = \lambda.
    \label{eq:core}
\end{equation}
The mean emitter number per ensemble is therefore directly accessible from the mean and
variance of the observed brightness distribution, with no knowledge of the single-emitter
brightness $b$ required.
Note that $N_\mathrm{sN\&B}$ estimates the population mean $\lambda = \langle N \rangle$,
not the emitter number $N$ of any individual ensemble, and is accordingly not an integer.
This is the central result of N\&B analysis~\cite{Digman2008, dalal2008}: the identical relation underlies the original liquid-diffusion formulation, and our spatial adaptation leaves it unchanged.

The most straightforward implementation of sN\&B uses physically discrete ensembles,
such as arrays of nanopillars etched into the host material.
Each pillar confines a random number of emitters drawn from the same Poisson distribution.
The brightness of each ensemble can be measured with standard confocal laser microscopy by directing the excitation beam onto each pillar
in turn.
Provided the pillar diameter is small compared to the excitation beam waist, the
excitation intensity is approximately uniform across the pillar cross-section, and the
simple estimator of Eq.~\eqref{eq:core} applies directly.

Equation~\eqref{eq:core} holds exactly only for noiseless measurement of an idealized
ensemble in which every emitter contributes the same brightness.
Two departures from this ideal arise in practice, and both inflate $\Var{I}$ and thereby
bias the estimator downward.
The first is emitter-to-emitter brightness variation, a multiplicative bias that is the subject of the remainder of this section; it can be
corrected whenever the brightness dispersion, quantified by its coefficient of variation
$\mathrm{CV}_b$, is independently characterized.
When left uncorrected it makes $N_\mathrm{sN\&B}$ a lower bound on the true $\lambda$.
The second is measurement noise.
Photon shot noise contributes variance proportional to the mean detected count;
read noise need not scale with signal. Their importance must be evaluated in
the units and integration time of the brightness observable.
However, error in aligning to each ensemble adds a variance scaling as
$\langle I \rangle^2$ that does not diminish with larger signal and must be characterized and
subtracted to recover $\lambda$ (Appendix~\ref{app:dynrange}).
Distinct from these two correctable biases is an ultimate limitation of the method: any
static ensemble-to-ensemble nonuniformity that does not shrink with greater signal or averaging.
This residual spread, $\mathrm{CV}_G$, caps the recoverable emitter number at
$1/\mathrm{CV}_G^2$, beyond which sN\&B reports a lower bound rather than an absolute
count, as is discussed further below.

\subsection{Measurement Noise}
\label{sec:noise}

A measurement adds instrumental variance to the physical brightness distribution.
Independent realignment can introduce multiplicative gain fluctuations, while
spectral fitting or photon counting adds measurement noise. Repeat measurements
characterize their combined variability; separating the components requires a
noise model, as in Sec.~\ref{sec:sic-results}.
For an independent gain with unit mean and variance $q$, and zero-mean additive
noise with variance $\sigma^2_\mathrm{det}$, the corrected population moment ratio is
\begin{equation}
 \frac{(1+q)\langle I\rangle^2}
 {\Var{I}-q\langle I\rangle^2-\sigma^2_\mathrm{det}}.
\end{equation}
Appendix~\ref{app:dynrange} derives the gain--signal cross term and the
uncertainty introduced by estimating this correction. Independent realignment
errors can be averaged down by repeated visits to each pillar; static gain
variation cannot be removed that way.

\subsection{Brightness Heterogeneity and Its Correction}
\label{sec:cvb-correction}

The assumption of identical emitter brightness is merely an approximation, and does not hold precisely in reality.
Emitters with different orientations, or those lying near etched surfaces or in regions of elevated local strain may have
different observed brightness from those in the pillar interior.
These effects introduce emitter-to-emitter brightness variation that the basic estimator~\eqref{eq:core}
cannot distinguish from Poisson number fluctuations.

To model this, we relax the identical-brightness assumption and let the $i^\text{th}$ emitter
contribute an independently drawn brightness $b_i$ with mean $\mu_b$ and
variance $\sigma_b^2$.
The ensemble intensity is then $I = \sum_{i=1}^{N} b_i$, and applying the Law of
Total Variance gives
\begin{align}
    \langle I \rangle &= \lambda \mu_b, \label{avgI_het} \\
    \Var{I} &= \lambda \left( \sigma_b^2 + \mu_b^2 \right). \label{varI_het}
\end{align}
Forming the sN\&B estimator from these modified moments we obtain
\begin{equation}
    N_\mathrm{sN\&B} = \frac{\langle I \rangle^2}{\Var{I}} =
    \frac{\lambda}{1 + \left(\frac{\sigma_b}{\mu_b}\right)^2} =
    \frac{\lambda}{1 + \mathrm{CV}_b^2},
    \label{eq:het_estimator}
\end{equation}
where $\mathrm{CV}_b \coloneqq \sigma_b / \mu_b$ is the coefficient of variation
of the single-emitter brightness.
Brightness heterogeneity therefore causes a systematic underestimate of $\lambda$ by a
factor $(1 + \mathrm{CV}_b^2)$.

Under this compound-Poisson model, brightness heterogeneity produces a one-sided
population bias: Eq.~\eqref{eq:het_estimator} is at or below $\lambda$.
Independent, zero-mean additive noise and the independent multiplicative gain
variation modeled below also lower the population moment ratio.
We therefore call it a lower bound on $\lambda$ in a model-dependent sense:
residual mean background, non-Poisson occupancy, adaptive optical selection, or
over-subtraction of instrumental variance can violate it, and a finite sample
can fall on either side. Recovering $\lambda$ additionally requires the
brightness dispersion and instrumental variance to be characterized.

If individual emitters can be identified, for example in a sparse sample where some
ensembles are known to contain exactly one emitter, $\mathrm{CV}_b$ can be measured
directly from the brightness distribution of those single emitters.
On the other hand, if single emitters cannot be distinguished, but empty ensembles ($N{=}0$) can be discriminated from nonempty ($N>0$),
the empty fraction $p(N{=}0)$ yields a brightness-free estimate of the mean emitter number by rearranging the definition of the Poisson distribution:
\begin{equation}
    N_\mathrm{empty} = -\ln p(N{=}0),
    \label{eq:lambda_empty}
\end{equation}
which is immune to brightness heterogeneity because it uses only the presence or absence
of signal.
Comparing it with the raw moment estimator $N_\mathrm{sN\&B}$ at the same ensemble class gives the expression
\begin{equation}
    \mathrm{CV}_b^2 = \frac{N_\mathrm{empty}}{N_\mathrm{sN\&B}} - 1,
    \label{eq:cvb_bootstrap}
\end{equation}
from which the bias factor $(1 + \mathrm{CV}_b^2)$ of raw sN\&B can then be corrected.
If neither of these methods can be applied, then the raw sN\&B estimator
(uncorrected for $\mathrm{CV}_b$) remains a lower bound on emitter number as described above.

\subsection{Static Gain Variation and the Estimator Ceiling}
\label{sec:gain-ceiling}

The corrections above handle brightness heterogeneity, which is measurable, and
instrumental noise, which is characterizable and subtractable.
What remains is static ensemble-to-ensemble variation in the measurement gain:
residual fabrication non-uniformity, position-dependent collection efficiency,
uncorrected targeting error.
By definition this includes whatever variation has not been
characterized and so cannot be subtracted.
These effects all rescale the total signal collected from a pillar: every emitter in
the pillar shares the same fabrication geometry, collection path, and beam alignment,
so their combined effect multiplies the pillar's brightness rather than adding counts
to it.
Modeling it as a multiplicative gain $G$ with $\langle G \rangle = 1$ and coefficient
of variation $\mathrm{CV}_G$, independent of $N$, each ensemble reports
$I = G \sum_i b_i$, and for identical-brightness emitters the law of total variance
gives
\begin{equation}
    \Var{I} = \left(1 + \mathrm{CV}_G^2\right) \lambda b^2
    + \mathrm{CV}_G^2\, \lambda^2 b^2.
\end{equation}
The raw estimator then returns
\begin{equation}
    N_\mathrm{sN\&B} = \frac{\langle I \rangle^2}{\Var{I}}
    = \frac{\lambda}{1 + \mathrm{CV}_G^2\left(1 + \lambda\right)},
    \label{eq:gain_ceiling}
\end{equation}
which tracks $\lambda$ while $\mathrm{CV}_G^2\,\lambda \ll 1$ but saturates at $1/\mathrm{CV}_G^2$ as $\lambda$ grows [Fig.~\ref{fig:accuracy}(c), Appendix~\ref{app:dynrange}] and the static spread eventually swamps the shrinking fractional Poisson fluctuation.

Table~\ref{tab:corrections} collects the three effects treated in this section.
Each inflates $\Var{I}$ and therefore biases the raw estimator downward; they differ
in how, and whether, they can be corrected.

\begin{table*}[htb]
\caption{The three effects that bias the raw sN\&B estimator, and their treatment.
All three inflate the measured variance, so each biases the estimate downward and the
population moment ratio remains a lower bound under the assumptions of
Sec.~\ref{sec:cvb-correction}.
The full variance budget is derived in Appendix~\ref{app:dynrange}.}
\label{tab:corrections}
\begin{ruledtabular}
\begin{tabular}{p{0.30\linewidth}p{0.28\linewidth}p{0.36\linewidth}}
Effect & Added variance & Treatment \\
\colrule
Instrumental noise (targeting error, shot and detector noise)
& $\propto \langle I \rangle^2$ (targeting); $\propto \langle I \rangle$ (shot)
& Characterized independently and corrected \\
Brightness heterogeneity $\mathrm{CV}_b$
& Multiplies estimate by $1/(1+\mathrm{CV}_b^2)$
& $\mathrm{CV}_b$ measured (from single emitters or the empty fraction) and divided out \\
Static gain spread $\mathrm{CV}_G$
& $\propto \langle I \rangle^2$, uncharacterized residual
& Caps the estimate at $1/\mathrm{CV}_G^2$ \\
\end{tabular}
\end{ruledtabular}
\end{table*}

\subsection{Optically Defined Ensembles}
\label{sec:optical-ensembles}

On an unpatterned surface, each position of the optical probe beam defines an ensemble.
Emitters contribute to observed brightness with different weights because excitation and collection vary
across the focal spot.
For a thin emitter layer, let $h(\mathbf r)$ denote this
detected spatial response, including both excitation and collection.
For Poisson-distributed emitters with uniform areal density $\rho$ and otherwise
identical brightness, the effective observation area and moment ratio are
\begin{equation}
    \begin{aligned}
        A_\mathrm{eff} &= \frac{\left(\int h\,dA\right)^2}{\int h^2\,dA}, \\
        \frac{\langle I \rangle^2}{\Var{I}_\mathrm{phys}} &= \rho A_\mathrm{eff}.
    \end{aligned}
    \label{eq:effective-area}
\end{equation}
Here $\Var{I}_\mathrm{phys}$ is the physical spatial variance after correcting for
instrumental noise.
The ratio therefore gives the mean emitter number in an effective observation area.
Additional emitter brightness heterogeneity that is independent of position introduces the same reduction factor as in Eq.~\eqref{eq:het_estimator}.

If the signal collected from an emitter follows a Gaussian profile with distance from the beam center, then $A_\mathrm{eff}=\pi w_0^2$ (provided we remain below optical saturation).
Here $w_0$ is the distance at which the signal falls to $1/e^2$ of its value at the center.
Converting the moment estimate to an areal density therefore requires characterizing the detected response.
Appendix~\ref{app:gaussian} derives this effective area for a Gaussian profile and discusses the effects of optical saturation and instrumental noise.

\section{Results}
\label{sec:results}

We first examine diamond nanopillars, whose low occupancy allows comparisons
with independent emitter counts determined by ODMR.
We then apply sN\&B to SiC nanopillars containing tens to hundreds of NV centers, a regime where no
independent count is available; sN\&B gives a count best interpreted
as a lower bound under the assumptions of Sec.~\ref{sec:cvb-correction}.
Finally, we investigate implanted diamond anvil surfaces, where the optical probe
defines the ensemble (Sec.~\ref{sec:anvil-results}).

Four estimators of the mean emitter number are used in the nanopillar analyses; Table~\ref{tab:estimators}
collects their definitions, inputs, and limits.
The two that rely on per-pillar occupancy information, $N_\mathrm{ODMR}$ and
$N_\mathrm{empty}$, provide reference comparisons for the diamond nanopillar arrays
at low occupancy.

\begin{table*}[htb]
\caption{The four estimators of the mean emitter number per pillar used in this work.
The first two constitute the sN\&B method; the last two are the reference estimators
used for comparison in the diamond nanopillar arrays.}
\label{tab:estimators}
\begin{ruledtabular}
\begin{tabular}{p{0.17\linewidth}p{0.25\linewidth}p{0.22\linewidth}p{0.28\linewidth}}
Symbol & Definition & Input & Limits \\
\colrule
$N_\mathrm{sN\&B}$ (raw)
& Raw sN\&B moment estimator, $\langle I \rangle^2/\Var{I}$ [Eq.~\eqref{eq:core}]
& Brightness of every pillar
& Lower bound (Sec.~\ref{sec:cvb-correction}) \\
$N_\mathrm{sN\&B}$ (corrected)
& $\mathrm{CV}_b$-corrected sN\&B estimate
& The raw estimate plus a $\mathrm{CV}_b$ characterization
& Residual static gain limits the recovered count \\
$N_\mathrm{ODMR}$
& Direct per-pillar ODMR count
& Resolvable ODMR resonances of every NV
& Fails for the largest pillars, where the confocal spot settles onto a single in-focus NV \\
$N_\mathrm{empty}$
& Poisson empty-fraction estimate, $-\ln p(N{=}0)$ [Eq.~\eqref{eq:lambda_empty}]
& Presence/absence discrimination only
& Fails as empty pillars become rare \\
\end{tabular}
\end{ruledtabular}
\end{table*}

\begin{figure}
    \centering
    \includegraphics[width=\linewidth]{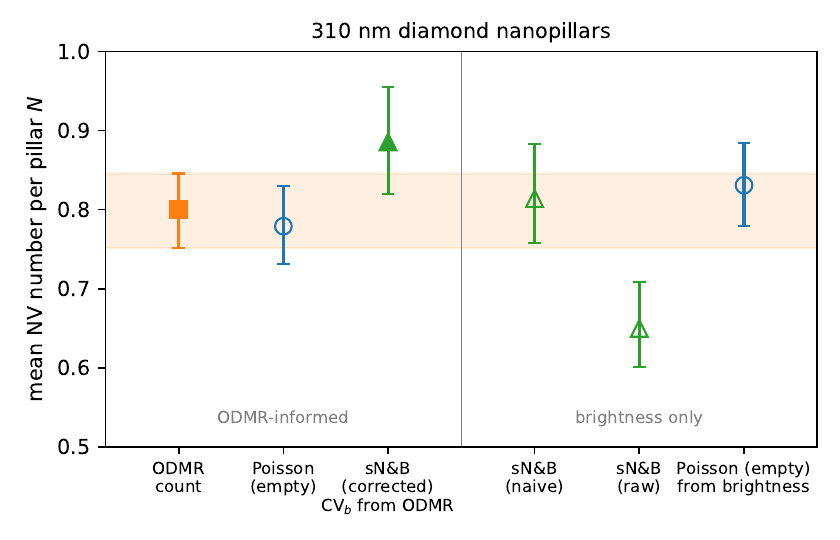}
    \caption{Brightness-derived occupancy and moment estimates for the 310~nm
    diamond array (482 pillars in the brightness-only measurement).
    The orange band marks the bootstrap interval of the ODMR mean count.
    Left of the divider are the ODMR-informed reference estimates and the moment
    estimate corrected with the diameter-specific single-emitter CV.
    Right of the divider are the brightness-only moment estimates before and after
    assigning zero brightness to mixture-classified empty pillars, followed by the
    empty-fraction estimate $N_\mathrm{empty}$ (open blue circle).
    Applying the occupancy-derived CV correction to the same moment estimate
    returns $N_\mathrm{empty}$ identically; the final point is therefore an
    occupancy estimate, not an independent corrected moment count.
    Brightness-only intervals are bootstrap 16/84 percentiles conditional on the
    fitted brightnesses and occupancy classification. Reference intervals are
    constructed as in Fig.~\ref{fig:two}(a).}
    \label{fig:hist}
\end{figure}

\subsection{Diamond Nanopillars: Comparison with ODMR}
\label{sec:diamond-results}

The diamond nanopillar measurements were conducted on five arrays of nanopillars (each containing roughly 480 pillars) on a single physical substrate, differing only in pillar diameter: 110, 210, 310, 410, and 510~nm (see Sec.~\ref{sec:methods}).
Each pillar was individually subjected to an ODMR measurement which aimed to identify the number of NV centers present.
Photoluminescence saturation curves were then measured on each pillar containing at least one defect.
For the 310~nm pillars, a second dataset collected saturation curves for every pillar, regardless of NV presence.

Because the density of emitters in this sample is low, the smaller pillars contain 2 or fewer NV centers, and thus 
ODMR provides a reliable mean count of emitters ($N_\mathrm{ODMR}$) which we use as a ground truth to compare against sN\&B.
The ODMR count breaks down for the largest pillar class, likely because the confocal spot no longer interrogates the full pillar volume and settles onto a single in-focus NV (as discussed below);
this manifests as a breakdown in the linear scaling of NV number with pillar cross-sectional area.

A second source of ground truth ($N_\mathrm{empty}$) comes from examining the fraction of pillars identified as empty by ODMR, $p(N{=}0)$, as given in Eq.~\eqref{eq:lambda_empty}.
Because this method relies only on discriminating presence and absence of NVs, it does not break
down in the way the direct ODMR count does.

Each pillar's photoluminescence saturation curve is fit to the following model:
\begin{equation}
    b(P) = b_\infty \frac{P/P_\mathrm{sat}}{1 + P/P_\mathrm{sat}},
\end{equation}
where $b_\infty$ is the maximum emission rate and $P_\mathrm{sat}$ is the
saturation power~\cite{PhysRevLett.124.223601}.
The measured saturation curves include a linear background term,
$c_\mathrm{bg}P$, fitted alongside the saturating contribution. A well-constrained
asymptote removes explicit excitation-power dependence under this model, but
fit uncertainty and changes in collection efficiency can still affect it.
Pillars identified as empty by ODMR are assigned a saturation brightness of zero.
We apply no targeting-error subtraction to these data, unlike the SiC analysis below:
relative to the Poisson signal the targeting variance scales as
$\mathrm{CV}_\mathrm{target}^2\lambda$, which the low emitter
occupancy and the automated pillar alignment (Sec.~\ref{sec:methods}) together render negligible.

With this data in hand, sN\&B is used to compute the mean NV center occupancy for each of the five pillar sizes.
This data, along with the two forms of ground truth for comparison, is plotted in Fig.~\ref{fig:two}(a).
Because we have access to the ground truth NV center count for each pillar, we can compute the $\mathrm{CV}_b$-induced bias
and compensate for it, as explained below.
Across the three sparsest arrays, the corrected sN\&B estimate agrees with both
$N_\mathrm{ODMR}$ and $N_\mathrm{empty}$ within the bootstrap confidence
intervals, with mean occupancies ranging from 0.10 to 0.89.

The two densest pillar arrays expose the failure modes of the two reference estimators,
$N_\mathrm{ODMR}$ and $N_\mathrm{empty}$ (Table~\ref{tab:estimators}).
At 510~nm, where 88\% of pillars are occupied, the ODMR count returns
$N_\mathrm{ODMR} = 1.21$ against $N_\mathrm{empty} = 2.11$ and
the corrected $N_\mathrm{sN\&B} = 2.59$.
It is likely that the direct count fails optically rather than by spectral crowding:
the 510~nm pillars are wide enough that the confocal spot may no longer interrogate the
full pillar volume, and the measurement settles onto a single in-focus NV.

If the same optical selection acts on the saturation measurement, it can alter
the number fluctuations used by sN\&B. As an illustrative limit, collecting one
random emitter from every occupied pillar gives
$(1+\mathrm{CV}_b^2)p/(1+\mathrm{CV}_b^2-p)\approx2.7$ at $p=0.88$ and the
provisional diameter-specific $\mathrm{CV}_b\approx0.55$
(Appendix~\ref{app:selection}). This example shows how an upward shift relative
to $N_\mathrm{empty}=2.11$ can arise at these parameters; it does not establish
the mechanism.
The empty-fraction estimate, which requires only the discrimination of presence from
absence, survives as ground truth at 510~nm.
Its sensitivity to misclassified empty pillars grows as $1/p(N{=}0)$, and at
410~nm the direct count agrees with sN\&B
($N_\mathrm{ODMR} = 1.78$, corrected $N_\mathrm{sN\&B} = 1.70$) against
$N_\mathrm{empty} = 1.29$, indicating that dim emitters below the ODMR contrast
gate are likely inflating the apparent empty fraction.
The moment-based sN\&B estimator, which weights every pillar by its intensity rather
than depending on a shrinking population of empty pillars or on resolvable resonances,
continues to rise linearly with pillar area as expected.

Through-origin fits to the data of Fig.~\ref{fig:two}(a) make this point in
aggregate: they give detected areal densities of $(12.2 \pm 0.5)$~NV/$\mu$m$^2$ for
sN\&B ($\chi^2_\nu = 0.69$) and $(10.3 \pm 0.3)$~NV/$\mu$m$^2$ for the empty-fraction
estimate ($\chi^2_\nu = 0.70$), while the ODMR count is grossly inconsistent
with a line through the origin ($\chi^2_\nu = 59$) as the densest array peels off.
Here $\chi^2_\nu$ is the reduced chi-squared of the fit: the sum of the squared
residuals, each weighted by its measurement uncertainty, divided by the number of
degrees of freedom.
Values near unity indicate scatter consistent with the stated uncertainties, while
values far above unity indicate that the model fails to describe the data.
The sN\&B and empty-fraction estimates remain linear over the 20-fold span in pillar area.
Both fitted densities count only detected emitters: missing dim emitters
lower them, while optical selection and imperfect corrections can bias them in
either direction.

\subsubsection*{Correcting for $\mathrm{CV}_b$}
\label{subsubsec:cvb}

We estimate the single-emitter brightness distribution separately for each pillar
diameter, using pillars assigned an ODMR count of one. This avoids mixing changes
in mean collection efficiency between geometries into the within-array brightness
heterogeneity. For diameters 110, 210, 310, 410, and 510~nm, respectively, we obtain
$\mathrm{CV}_b = 0.43^{+0.05}_{-0.06}$, $0.37^{+0.02}_{-0.03}$,
$0.52^{+0.02}_{-0.03}$, $0.59^{+0.04}_{-0.05}$, and
$0.55^{+0.02}_{-0.02}$.
Each array's moment estimate is multiplied by its own $(1+\mathrm{CV}_b^2)$.
The corrections for the 410 and 510~nm arrays are provisional because the
single-emitter assignments rely on the ODMR counting procedure whose limitations
are discussed above.

The corrected-count intervals are obtained by resampling whole pillar records
within each diameter class and re-estimating both the brightness moments and
$\mathrm{CV}_b$ in every replicate. This retains the dependence between the
calibration subset and the full brightness distribution. We use 4000 replicates
and report the 16th and 84th percentiles; occupancy labels are held as observed,
so these intervals do not include systematic classification errors.
Uncertainties written $x\pm\sigma$ denote one-standard-error fit uncertainties.
The ODMR mean-count intervals are bootstrap percentiles, whereas the
ODMR-derived empty-fraction intervals transform the binomial standard error
of the measured empty fraction through $-\ln p(N=0)$.

\subsubsection*{Recovering $\mathrm{CV}_b$ Without Ground Truth}

The measurement of $\mathrm{CV}_b$ from ODMR-confirmed single-NV pillars requires ground-truth occupancy data that is generally unavailable, for example for a poorly understood emitter species.
As discussed above, this bias can still be corrected when only brightness data is available, provided the density of the emitters is low enough.
We therefore test the in-situ calibration of Eq.~\eqref{eq:cvb_bootstrap} on the same
data.
Using the sparsest array (110~nm) as the calibration class,
$\sqrt{N_\mathrm{empty}/N_\mathrm{sN\&B} - 1}$, with $N_\mathrm{sN\&B}$ the raw
uncorrected estimate, yields
$\mathrm{CV}_b = 0.52^{+0.05}_{-0.06}$, in agreement with the
diameter-matched directly measured value of $0.43^{+0.05}_{-0.06}$.
The heterogeneity correction is therefore recoverable from occupancy statistics alone,
with no per-emitter measurements of any kind.

\subsubsection*{Brightness-Derived Occupancy and In-Situ Calibration}

Using every pillar's fitted saturation rate without occupancy classification gives
$N_\mathrm{sN\&B}=0.81$, close to the ODMR mean count of 0.80.
Residual brightness assigned to empty pillars changes the intensity moments, so
this numerical proximity alone is not evidence of agreement with the model.
Classifying empty pillars from the brightness data using a two-component mixture
(Appendix~\ref{app:mixture}) and assigning them zero intensity yields
$N_\mathrm{sN\&B}=0.65^{+0.06}_{-0.05}$.
The same classification gives the brightness-derived empty-fraction estimate
$N_\mathrm{empty}=0.83^{+0.05}_{-0.05}$, consistent with the ODMR reference
(Fig.~\ref{fig:hist}). This demonstrates an occupancy measurement using brightness
alone, without per-pillar ODMR input.

Under the compound-Poisson model, comparing these two estimates calibrates the
brightness dispersion through Eq.~\eqref{eq:cvb_bootstrap}.
The resulting $\mathrm{CV}_b=0.53^{+0.05}_{-0.07}$ can be compared with the independent
single-emitter characterization for this diameter,
$0.52^{+0.02}_{-0.03}$, as a consistency check.
The brightness-derived interval resamples pillars jointly in the empty-fraction
and moment estimates, holding the saturation fits and mixture assignments fixed;
it does not include uncertainty in the classifier or its model assumptions.
Correcting the moment estimate using this calibration on the same dataset gives
\begin{equation}
    (1+\mathrm{CV}_b^2)N_\mathrm{sN\&B}=N_\mathrm{empty}
\end{equation}
by construction, so this step is a calibration rather than a test.
A test would determine the correction on a sparse sample and apply it unchanged
to a denser one with the same pillar geometry and optics.

\subsection{4H-SiC Nanopillars: Moderate-Density Ensembles}
\label{sec:sic-results}

We now apply sN\&B to the SiC sample, which contains nanopillars ranging in diameter from 300 to 700~nm.
NV centers in 4H-SiC have a structure broadly similar to their diamond counterparts but
occur in four inequivalent lattice sites, each of which exhibits its own zero-phonon line (ZPL) ranging
in wavelength from about 1180~nm to 1242~nm~\cite{sato2020, Wang2020}.
In what follows, we focus exclusively on the 1242~nm line, which corresponds to the $hk$-oriented defect.
The NV centers in our sample were formed by nitrogen ion implantation at a dose of 10$^{13}$ cm$^{-2}$ (see Sec.~\ref{sec:methods}).
When comparing this implantation to measurements of SiC NV center formation yield in the literature~\cite{PhysRevLett.124.223601, sato2019}, we expect to find tens to hundreds of NV centers in these nanopillars, beyond the practical range of $g^{(2)}$ and ODMR counting.
Indeed, previous work has already shown that ensemble $T_2$ measurements on SiC NV centers have very low sensitivity to
implant dose (and thus implicitly to NV center number)~\cite{PhysRevLett.124.223601}.

The choice of detection scheme depends on both noise and spectral information.
Photon counting and integrating detection can each be spectrally resolved or
broadband: a photon counter can be coupled to a scanning monochromator, while
an array detector at a spectrograph records many wavelengths simultaneously.
Photon shot noise affects both, and integrating detectors add read noise.
Laser-power fluctuations alter the signal with either detection architecture.

For SiC we use spectrally resolved detection: the 1242~nm ZPL is fitted to a
Lorentzian plus a linear background, and its fitted area is the brightness
observable. This separates the target line from smooth overlapping emission
from other defect populations. A broadband measurement lacking sufficient
spectral discrimination generally mixes their means and variances and can bias
the apparent target count (Appendix~\ref{app:snspd-fail}). Spectral
separation, rather than the counting or integrating nature of the detector,
is the relevant distinction here.

One hundred distinct pillars were measured for each diameter, with a 600~s
integration time per spectrum and unchanged acquisition settings. Detector and
realignment noise were estimated from the spectral fits and repeated visits to
three reference pillars per diameter. We apply sN\&B after correcting for these
instrumental contributions (Appendix~\ref{app:sic-noise}).
Figure~\ref{fig:two}(b) shows the apparent count per diameter, with nominal
68\% bootstrap intervals that include noise-calibration uncertainty.

A common-density fit to these five estimates gives
$\rho=\SicDensity$~cm$^{-2}$, corresponding conditionally to an $hk$ yield of
$(\SicYield)\%$ per implanted nitrogen ion. The reduced chi-squared is
$\SicChiReduced$ on four degrees of freedom. The inference is provisional:
the reference sample is small, and its noise calibration is assumed to transfer
to the population pillars. Linear area scaling is a consistency check rather than
independent evidence for the model.

These values are reported without a brightness-heterogeneity correction
and are therefore lower bounds in the sense of Sec.~\ref{sec:cvb-correction}.
No empty pillars or resolvable single emitters are available in these SiC data,
so neither in-situ calibration of $\mathrm{CV}_b$ is available, and the diamond value
cannot simply be transferred: $\mathrm{CV}_b$ convolves intrinsic emitter properties
with the collection geometry and the choice of brightness observable, all of which
differ between the two systems.
The diamond measurement does, however, establish the plausible scale of the correction.
For illustration, if the SiC $\mathrm{CV}_b$ were 0.5, within the range
measured in diamond,
the true density and yield would be roughly 25\% above the quoted values.
If the brightness dispersion is independent of diameter, this correction is a
uniform rescaling and preserves linearity with area.

Care is required when comparing this yield with the literature, because the values
reported there ($\sim$4.3\%~\cite{Wang2020} and $\simeq1.2$\%~\cite{sato2019}) count
all four NV configurations, whereas our measurement probes only the $hk$ configuration
through its 1242~nm ZPL.
Assuming all four orientations of NV form with equal likelihood, our result corresponds
to a total NV formation yield of approximately 1.7\%, and the brightness-heterogeneity
correction discussed above would raise it further to roughly 2\%.
This conditional extrapolation lies in the reported range: it exceeds the
$\simeq1.2$\% of Ref.~\cite{sato2019} and lies within a factor of a few of the
$\sim$4.3\% of Ref.~\cite{Wang2020}.
Any remaining difference from the latter may reflect our use of high-purity
semi-insulating (HPSI) silicon carbide as a substrate, compared with the n-type
material used in previous work.

\subsection{Diamond Anvils: Optically Defined Ensembles}
\label{sec:anvil-results}

\begin{figure*}[t]
\centering
\includegraphics[width=\textwidth]{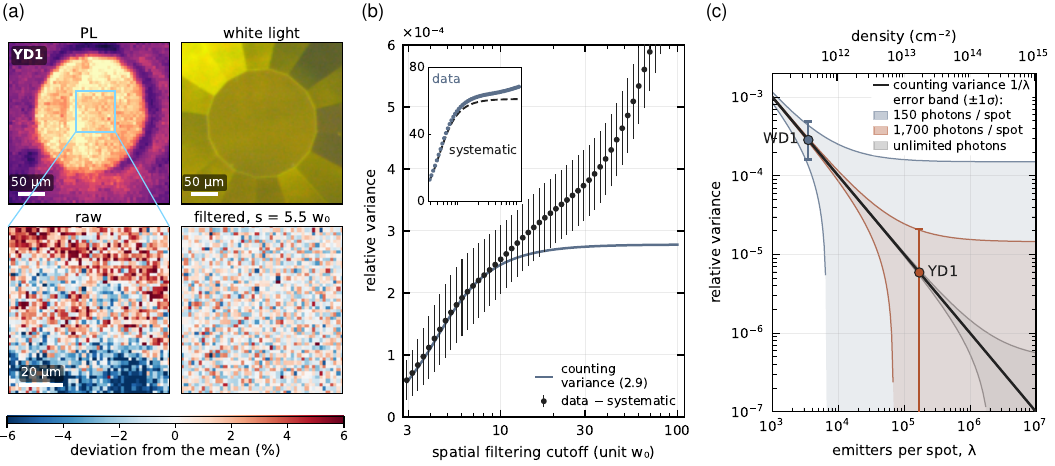}
\caption{Spatial N\&B on implanted diamond anvils.
(a)~Anvil image for YD1. Top: photoluminescence (PL) map of the culet, averaged over four scans with 50~$\mu$s dwell, and a
white-light image at the same scale. The cyan box marks the field of the counting
scans. Bottom: one counting scan with 1~ms dwell, shown as the deviation from its mean
before and after the removal of the line means and the Gaussian high-pass filter with cutoff $s=5.5\,w_0$.
(b)~Extraction of the counting variance for WD1. Points: relative variance, $\mathrm{Var}(I)/\langle I\rangle^2$, after
subtracting the photon-counting noise, versus the filter cutoff $s$; error bars are leave-one-out jackknife standard errors
over eight 1~ms scans. Inset: measured variance (data) and photon-counting noise (systematic) before the subtraction. Line:
largest white-noise curve below the data at all cutoffs; its amplitude, $2.9\times10^{-4}$, estimates the counting variance.
(c)~Reach of the present measurements. Black line: counting variance $1/\lambda$ versus the number of emitters per spot,
$\lambda=\rho A_\mathrm{eff}$. Shaded bands: predicted $\pm1\sigma$ error of the measured variance for
150 and 1{,}700 photons per spot per scan and for unlimited photons, with the present noise calibration; the bands thus show
the limits of the present measurements, not of the method. Bars: 68\,\%
basic-bootstrap intervals of the counting variance for WD1 and YD1.}
\label{fig:anvil}
\end{figure*}

We next investigate ensembles of emitters, nominally nitrogen-vacancy (NV$^-$) centers, in the flat culets of implanted diamond anvils prepared
for quantum sensing under high pressure. These measurements examine the extension of sN\&B to ensembles defined by the
optical probe, as described in Sec.~\ref{sec:optical-ensembles}. We tested two types of diamond: type~Ib (YD1 and YD2), which contains abundant substitutional nitrogen (about 100~ppm), and type~IIa (WD1), which is
nearly nitrogen-free (see Sec.~\ref{sec:anvil-methods}). In the type~Ib anvils, $^{12}$C implantation creates vacancies that pair with the native
nitrogen during annealing, so we expect more emitters than implanted ions. In the type~IIa anvil, $^{14}$N
implantation supplies both the nitrogen and the vacancies, so the emitter number is capped by the dose, and only a fraction
of the nitrogen converts.
In the carbon-implanted anvils, however, each ion creates multiple vacancies (SRIM) and can form several NVs within one spot;
the NV count is then not Poisson, and sN\&B counts at most the implanted ions (Appendix~\ref{app:multiplicity}).

Figure~\ref{fig:anvil}(a) shows confocal scans of YD1. The 532~nm laser is raster-scanned across the culet with a 1~ms dwell per
pixel, and 6--8 repeated scans are recorded per anvil. Laser intensity noise, which changes little during a scan
line, is removed by subtracting the mean of each line, and the photon-counting noise is characterized independently and
subtracted (Sec.~\ref{sec:anvil-methods}). Unlike the nanopillars, the culet carries a continuous emitter
layer, and each pixel samples an ensemble of area $A_\mathrm{eff}=\pi w_0^2$ (Sec.~\ref{sec:optical-ensembles}), where the beam waist $w_0$ is
about 0.55~$\mu$m. Because the pixel pitch (about $3w_0$) exceeds the spot, fluctuations in emitter number and
brightness are uncorrelated between pixels (spatially white), whereas the residual non-uniformity of the culet
(Sec.~\ref{sec:gain-ceiling}) varies on scales much larger than $w_0$ [Fig.~\ref{fig:anvil}(a), raw]. A Gaussian high-pass spatial
filter~\cite{Trullo2013,Hur2014,Nolan2017} suppresses this long-wavelength variation and passes a known fraction of the white noise [Fig.~\ref{fig:anvil}(a), filtered].
We estimate the counting variance as the amplitude of the largest white-noise curve that stays below the noise-subtracted variance
at all cutoffs
[Fig.~\ref{fig:anvil}(b)].

From this analysis we obtain $\rho=\WDoneDensity$~cm$^{-2}$ for WD1 and an apparent density $\rho=\YDoneDensity$~cm$^{-2}$ for YD1. For YD2 the estimated counting variance
is negative or consistent with zero, and no density can be given. Assuming the more likely $^{14}$N implantation condition of $3\times10^{12}$~cm$^{-2}$ at 30~keV
(Sec.~\ref{sec:anvil-methods}), the WD1 density corresponds to an apparent nitrogen-to-NV yield of approximately 12\,\%,
at the upper end of reported yields for keV nitrogen implantation~\cite{Healey2020,Antonov2014}.
Under this assignment, the density also corresponds to about 0.14\,\% of the vacancies simulated with SRIM, a fraction typical for ion
implantation~\cite{Waldermann2007,Healey2023}.
Because unequal emitter brightness (Sec.~\ref{sec:cvb-correction}), residual non-uniformity finer than the filter scale
(Sec.~\ref{sec:gain-ceiling}) and laser intensity changes within a scan line add variance,
they bias the population density estimate downward under the adopted model.
For YD1, the nominal estimate is about ten times the implanted carbon density,
more than sN\&B can return when NVs form in groups (Appendix~\ref{app:multiplicity}), so we give no yield for YD1.
Two explanations are plausible, and the present scans cannot distinguish them. First, the anvil may contribute a nearly uniform
background, from native NVs, NVs deeper in the anvil, or light collected after total internal reflection, which would raise
$\langle I\rangle$ without adding variance and so inflate the estimate (Appendix~\ref{app:snspd-fail}).
Second, the detected spot may be larger than assumed: $w_0$ is the calculated diffraction limit, and a focus error of
about 5~$\mu$m would enlarge $A_\mathrm{eff}$ about tenfold and bring the YD1 estimate to roughly the implanted density
(Sec.~\ref{sec:anvil-methods}), though neighboring pixels would then partly overlap, so this is only approximate. A larger spot would lower the WD1 density, and its 12\,\% yield, by the same factor.

Figure~\ref{fig:anvil}(c) summarizes the practical reach of our measurements. The solid line is the counting variance $1/(\rho A_\mathrm{eff})$, and
the shaded bands show the predicted $\pm1\sigma$ error of the measured variance for our acquisitions (150 and 1{,}700
photons per spot in each 1~ms scan) and for unlimited photons. At low density the counting variance is large and the band
follows the line closely, so $\rho$ is well determined. As the density increases, the counting variance becomes
comparable to its measurement error; where the lower edge of the band falls to zero, the counting variance can
no longer be distinguished from zero and the interval of $\rho$ has no upper end. This occurs at $\rho$ of about $7\times10^{11}$ and
$7\times10^{12}$~cm$^{-2}$ for 150 and 1{,}700 photons per spot. WD1 lies within the reach of its acquisition, and its
measured error matches the predicted band, whereas the apparent YD1 density lies beyond its reach. Even with unlimited photons, the present laser
intensity noise, through its changes within a scan line, caps the measurement at about $10^{14}$~cm$^{-2}$. Collecting more photons per pixel would extend the reach of our acquisitions, and better laser stabilization would raise this cap.

\section{Discussion}
\label{sec:discussion}

Emitter formation is, on most platforms, a stochastic process that no fabrication step controls exactly.
sN\&B uses that randomness to determine the emitter density and requires spatially Poisson-distributed formation, detectable photoluminescence, and many nominally identical ensembles measured independently.
Brightness heterogeneity and instrumental noise must also be accounted for when interpreting the inferred density.
As we have demonstrated, this enables emitter quantification well beyond the range amenable to common techniques.
Notably, nothing in these requirements demands fabricated structures.
The nanopillar arrays used here are one convenient realization of many identical ensembles; the excitation spot itself can equally define the ensemble on unpatterned material.
This extension, described in Sec.~\ref{sec:optical-ensembles} and Appendix~\ref{app:gaussian}, gives the areal emitter density once the effective observation area is characterized.
It avoids the lateral targeting error associated with nanopillars, since repositioning the beam selects a new ensemble rather than misaddressing a fixed one.
For WD1, the anvil measurements yield an areal density of
$\rho=\WDoneDensity$~cm$^{-2}$ under the adopted Gaussian-response model.
For the type~Ib anvils, YD2 gives no resolved density, and YD1 gives an apparent
density above what the implant can support, which we attribute to an unresolved
background or a larger focus spot. Measuring the focus spot size would test the
second explanation, while more detected photons and improved laser stability would
raise the highest density these measurements can resolve (Sec.~\ref{sec:anvil-results}).

Two further limitations apply to nanopillar measurements.
First, realignment noise can increase the measurement cost.
For a fixed one-visit-per-pillar protocol with known targeting variance, maintaining precision in the targeting-dominated regime requires $M\propto\lambda^2$.
For illustration, a targeting CV of 7\% and 500 independent measurements give a 10\% precision limit near $\lambda=120$ in the large-occupancy approximation.
Reference-calibration uncertainty and alternate allocations to repeated visits modify this result [Fig.~\ref{fig:accuracy}(a,b), Appendix~\ref{app:dynrange}].
Second, any pillar-to-pillar variation that does not shrink with $\lambda$ (residual fabrication non-uniformity, position-dependent collection efficiency, uncorrected targeting error) imposes a ceiling on the estimator itself: a static gain spread $\mathrm{CV}_G$ adds a constant term to the fractional variance while the Poisson term falls as $1/\lambda$, so the raw estimate saturates at $1/\mathrm{CV}_G^2$ no matter how large the true $\lambda$ grows [Eq.~\eqref{eq:gain_ceiling}, Fig.~\ref{fig:accuracy}(c)].
In this gain model the population moment ratio remains a lower bound, but no longer tracks the true count at high occupancy.
A plateau against an independently controlled density change can indicate this limitation.
Loss of histogram skewness alone is not diagnostic, since even an ideal Poisson distribution becomes less skewed at larger mean count.

\section{Experimental Methods}
\label{sec:methods}

\subsection{Diamond Nanopillars}

The diamond nanopillar arrays are a commercial product of QZabre AG and follow the
double-cone waveguide geometry of Ref.~\cite{zhu2023multicone}; the inductively coupled
plasma etch recipes used to define them are proprietary to QZabre.
$^{15}$N ions were implanted at an energy of 7~keV and a fluence of
$1.5 \times 10^{10}$~ions/cm$^2$, and NV centers were formed by low-pressure,
high-temperature (LPHT) annealing.

The arrays were measured in a QZabre commercial quantum confocal microscope, in which
image recognition finds and tracks each pillar automatically.
The system uses an objective of NA 0.75, a 515~nm excitation laser delivering up to
100~mW, and a microwave source sweeping 0.6--6~GHz at up to 36~dBm for ODMR.
NV photoluminescence is collected on a single-photon avalanche diode (SPAD) module.
NV presence was assessed using zero-field ODMR. Subsequent orientation measurements
used a magnetic field of approximately 5~mT applied sequentially along the four
NV-axis directions.

\subsection{4H-SiC Nanopillars}

The SiC sample was fabricated from a commercially sourced HPSI 4H-SiC wafer (Wolfspeed).
The wafer was diced into 5 mm x 5 mm pieces, which were then implanted with nitrogen ions (CuttingEdge Ions, LLC) at an energy of 700~keV and a dose of 10$^{13}$ cm$^{-2}$, placing the peak nitrogen concentration at a depth of approximately 800~nm as simulated by Stopping and Range of Ions in Matter (SRIM).
Arrays of circles defining pillar diameters from 300 to 700~nm were patterned in a layer of 350 nm PMMA resist by e-beam lithography.
A hard mask (50 nm nickel on top of a 5 nm Ti adhesion layer) was then deposited on the pattern by e-beam evaporation, and the PMMA was lifted off.
The samples were then etched by inductively coupled plasma reactive ion etching (ICP-RIE) using SF$_{6}$ and O$_{2}$ to produce pillars 1.6 $\mu$m in height.
The metal hard mask was then removed by wet etching in Transene etchants.

The sample was mounted in a 1.6 K optical cryostat (Montana Instruments xp100) fitted with a 100x microscope objective with 0.85 NA.
Measurements were performed without an applied magnetic field.
NV photoluminescence was excited at 785~nm and collected on a spectrometer (Teledyne HRS-750).
For each pillar, the excitation beam was manually aligned and spectrum integrated for 600~s.

\subsection{Diamond Anvils}
\label{sec:anvil-methods}

We studied three single-crystal diamond anvils with flat culets. YD1 and YD2
were type Ib diamonds from Almax Easylab with culet diameters of 200 and
400~$\mu$m, respectively.
Both were implanted with $^{12}$C at 12~keV
($4.5\times10^{11}$~cm$^{-2}$) and 30~keV
($1.35\times10^{12}$~cm$^{-2}$), supplying vacancies for NV formation from
native substitutional nitrogen. WD1 was a type IIa diamond from Almax Easylab whose implantation
history was uncertain owing to ambiguity in the sample catalogue. The two
possible $^{14}$N implantation conditions were 25~keV at
$1\times10^{9}$~cm$^{-2}$ or 30~keV at $3\times10^{12}$~cm$^{-2}$.
Based on the measured photoluminescence brightness, we consider the 30~keV
assignment more likely.
After implantation, the anvils were annealed in a vacuum furnace: heated to
400~$^\circ$C over 12~h and held for 8~h, to 800~$^\circ$C over 12~h and held
for 8~h, and to 1200~$^\circ$C over 12~h and held for 2~h, then cooled to room
temperature over 12~h.
Before measurement, the culets were cleaned to remove dust and the anvils were mounted
culet-up with adhesive putty on a steel post. Measurements were performed
outside a pressure cell, in air at room temperature, without an applied
magnetic field.

Vacancy creation by the implants was estimated with SRIM, which gives on
average 69 vacancies per implanted $^{12}$C ion for YD1 and YD2 (dose-weighted
over 12 and 30~keV) and 86 per 30~keV $^{14}$N ion for WD1, with vacancy
profiles peaking about 20 and 30~nm below the surface, respectively.

Photoluminescence was measured using a home-built scanning confocal microscope.
A 532~nm laser delivered approximately 0.6~mW at the objective (Mitutoyo Plan Apo NA~0.42), with
the beam scanned across the culet using a two-axis galvanometer. Emission
collected through the same objective was descanned, separated from the
excitation by a dichroic mirror, and passed through a 633~nm long-pass filter and an
OD~1 neutral-density filter before detection by a single-photon counting
module connected to an NI data-acquisition counter. Excitation power and
detection settings were unchanged between samples. Prior power-dependent
checks on the microscope showed approximately linear photoluminescence in
this low-power regime. Focus was optimized manually and then by automated
objective-piezo tracking, and held fixed during each counting dataset.
Lateral distances were calibrated against the known culet diameters. Assuming
uniform collection over the illuminated region, we modeled the detected
lateral response as a Gaussian with a $1/e^2$ radius
$w_0\approx0.43\times532~\mathrm{nm}/\mathrm{NA}\approx0.55$~$\mu$m,
giving $A_{\mathrm{eff}}=\pi w_0^2\approx0.95$~$\mu$m$^2$. The detected
spatial response was not measured directly; a focus depth error of a few micrometers would enlarge
$A_\mathrm{eff}$ several-fold and lower the inferred densities by the same factor.
The quoted density intervals propagate scan-to-scan variability and photon-noise-calibration uncertainty,
but do not include uncertainty in this assumed spatial response.

\begin{figure*}[t]
\centering
\includegraphics[width=\textwidth]{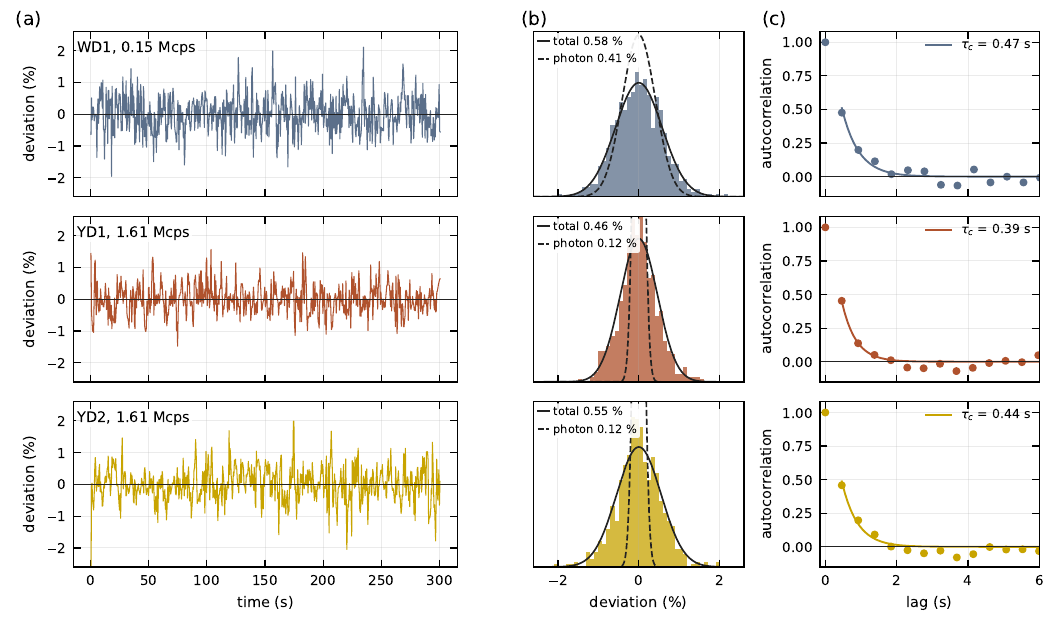}
\caption{Laser intensity noise from the parked 300~s traces: (a)~trace, (b)~distribution with the total and photon-noise widths, (c)~autocorrelation with the fit giving the correlation time $\tau_c$.}
\label{fig:anvil-laser}
\end{figure*}

Counting scans covered $66\times69$~$\mu$m with $42\times42$ pixels for WD1,
$86\times89$~$\mu$m with $54\times54$ pixels for YD1, and
$231\times281$~$\mu$m with $150\times150$ pixels for YD2. The pixel pitch was
1.5--1.9~$\mu$m ($\sim3w_0$); under the adopted response model, this makes
Poisson emitter-number fluctuations approximately uncorrelated between
neighboring pixels. Each line was scanned forward and back with a 1~ms dwell
per pixel on each pass; only forward-pass counts were retained. Six scans
were analyzed for each type~Ib anvil and eight for WD1, including two WD1
scans over a slightly larger $50\times50$-pixel field at the same pitch. The
counting field of each anvil was also scanned twice with a 5~ms dwell and
once (YD2: twice) with a 50~$\mu$s dwell, and survey scans of the whole culet
were taken with a 50~$\mu$s dwell. Laser intensity noise
was characterized using a
300~s count-rate trace at a fixed position on each culet, with approximately
0.38~s integration per reading at 0.46~s intervals (Fig.~\ref{fig:anvil-laser}).

Images were analyzed individually without registration. After trimming four
pixels from each edge, each image was divided by a Gaussian-smoothed copy
(55~$\mu$m full width at half maximum), and unity was subtracted to obtain
fractional residuals. The mean of each scan line was then subtracted:
because a line is recorded in 0.04--0.15~s, several times shorter than the
0.4--0.5~s correlation time of the laser intensity noise in
Fig.~\ref{fig:anvil-laser}(c), this noise changes all pixels of a line by nearly
the same factor and is removed with the line mean, leaving only the intensity
changes within a line. The residuals were then high-pass filtered to
suppress long-wavelength non-uniformity,
\begin{equation}
H(k;s)=1-\exp\!\left(-\frac{k^2\sigma^2}{2}\right),\qquad \sigma=\frac{s}{2.355},
\end{equation}
with cutoff widths $s$, the full width at half maximum of the removed
Gaussian, from the pixel pitch to $100w_0$. Noise that is uncorrelated
between pixels (white noise) is spread evenly over all spatial frequencies, so
the filter keeps a known fraction of its variance,
$f_c(s)=\langle H(k;s)^2\rangle_k$, the average of $H^2$ over spatial
frequencies, with $H=0$ at $k_x=0$ for the removed line means.
The photon-counting noise is white: it contributes a fractional variance
$F/N_\gamma$ before the filter and $(F/N_\gamma)f_c(s)$ after it, where $N_\gamma$
is the number of detected photons per pixel and $F$ is the Fano factor of the
detector. $F$ depends on the count rate $R$: the 42~ns dead time $\tau$ of the
single-photon counting module (Excelitas SPCM-AQRH-64-FC) suppresses count
fluctuations, $F\approx(1-R\tau)^2$, while afterpulsing adds a small excess.
$F$ therefore differs between anvils and was measured for each from the
50~$\mu$s scans, in which photon-counting noise dominates the variance. With
the same spatial filters (the line means were not removed here: successive
lines are only 4--15~ms apart, so the filter already removes the laser
noise), the white-noise part of their filtered variance at
cutoff widths up to $5.5w_0$ (at the pixel pitch alone for scans with coarser
pixels) gives $F/N_\gamma$. We used the 50~$\mu$s scans of the counting fields and
the survey scans at the finest available pixel pitch (2.7~$\mu$m for WD1,
5.4~$\mu$m for YD1 and YD2), the latter restricted to 80\,\% of the fitted
culet radius to exclude the culet edge. This gave $F=0.968\pm0.020$ for WD1
at 0.15~Mcps and $0.874\pm0.023$ and $0.889\pm0.007$ for YD1 and YD2 at
1.6--1.7~Mcps, consistent with comparisons of the 1 and 5~ms scans of the
same fields.

\begin{figure*}[t]
\centering
\includegraphics[width=\textwidth]{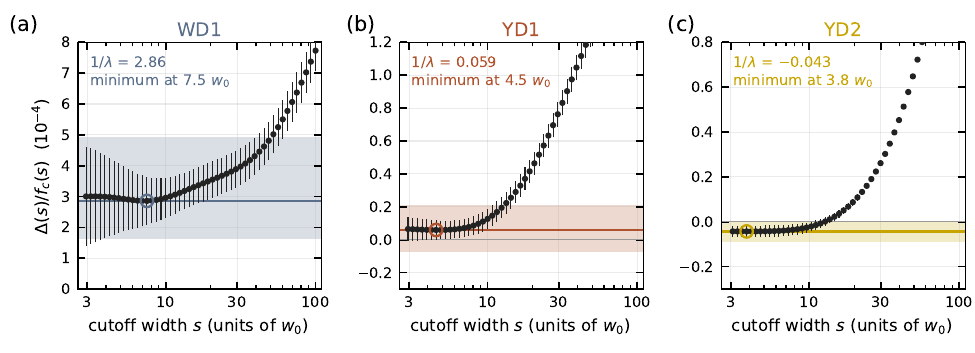}
\caption{$\Delta(s)/f_c(s)$ of the 1~ms scans; its minimum (circle) estimates the counting variance $1/\lambda$ (line; band, 68\,\% interval).}
\label{fig:anvil-ratio}
\end{figure*}

The noise-subtracted variance of the 1~ms scans,
\begin{equation}
\Delta(s)=V(s)-\frac{F}{N_\gamma}\,f_c(s),
\end{equation}
where $V(s)$ is the filtered variance, contains the counting variance
$1/\lambda$, which is white, and the variance $T(s)$ of the culet
non-uniformity and of laser intensity changes within a line, which can only
add variance:
\begin{equation}
\Delta(s)=\frac{f_c(s)}{\lambda}+T(s),\qquad T(s)\ge0 .
\end{equation}
Hence
\begin{equation}
\frac{\Delta(s)}{f_c(s)}=\frac{1}{\lambda}+\frac{T(s)}{f_c(s)}\ \ge\ \frac{1}{\lambda}.
\end{equation}
\begin{samepage}
In the population model, this inequality holds at every cutoff. We estimate the counting variance by the amplitude of the largest white-noise curve below
the measured $\Delta(s)$ (Fig.~\ref{fig:anvil-ratio}):
\par
\begin{equation}
\widehat{\lambda^{-1}}=\min_s\frac{\Delta(s)}{f_c(s)}.
\end{equation}
\end{samepage}
Sampling fluctuations and uncertainty in the subtracted photon noise can move this minimum below the population value.
The uncertainties of the estimate are 68\,\% basic-bootstrap intervals from
10{,}000 replicates; each replicate resamples the 1~ms scans, draws $F$ from
its uncertainty, and
repeats the analysis. Where the interval extends below zero, as for YD1,
higher values of $\lambda$ cannot be excluded and the interval of $\lambda$
has no upper end; where the estimated counting variance itself is negative, as for YD2,
no $\lambda$ is given.

\begin{acknowledgments}
We acknowledge support from NSF CAREER (Award 2047564), AFOSR Young Investigator Program (Award FA9550-23-1-0266), and the U.S. Department of Energy, Office of Science, Basic Energy Sciences via Grant No. DE-SC0026470. NYY acknowledges support from a Brown Investigator award. NRG acknowledges support from UC Noyce Initiative Graduate Fellowship. PS acknowledges support of Spanos Semiconductor Manufacturing Award.
This work was supported in part by the AFOSR DURIP Award Agreement No. FA9550-25-1-0111.
This work was supported by CITRIS and the Banatao Institute at the University of California.
Work at the Molecular Foundry was supported by the Office of Science, Office of Basic Energy Sciences, of the U.S. Department of Energy under Contract No. DE-AC02-05CH11231.
Part of this study was carried out at the UC Davis Center for NanoMicro Manufacturing (CNM2).
\end{acknowledgments}

\appendix

\section{Continuous Ensembles Defined by Gaussian Excitation}
\label{app:gaussian}

Here we derive the Gaussian specialization of the optically defined ensembles
introduced in Sec.~\ref{sec:optical-ensembles}, and examine the effects of optical
saturation and measurement noise.
Suppose the emitters are distributed across a plane as a spatial Poisson point process
with uniform areal density $\rho$, and the sample is illuminated by a Gaussian beam
operating well below optical saturation, so that an emitter at radial distance $r$ from
the beam center contributes a brightness
\begin{equation}
    b(r) = b_0 \exp\left(-\frac{2r^2}{w_0^2}\right),
\end{equation}
where $b_0$ is the peak detected brightness and $w_0$ is the $1/e^2$ radius
of that detected response. Identifying it with the excitation waist assumes
approximately uniform collection across the illuminated layer; a confocal
measurement generally weights both excitation and collection.
This position-dependent weighting is not a random heterogeneity of the kind treated in
Sec.~\ref{sec:cvb-correction} but a known, smooth function of position, and it is
accounted for exactly: because the emitter positions form a Poisson process, the mean
and variance of the collected intensity follow from Campbell's theorem as continuous
integrals of the brightness profile,
\begin{align}
    \langle I \rangle &= \rho \int_{0}^{\infty} b(r)\, 2\pi r\, dr
    = \rho b_0 \left(\frac{\pi w_0^2}{2}\right), \label{avgI_bulk} \\
    \Var{I}_\mathrm{phys} &= \rho \int_{0}^{\infty} b(r)^2\, 2\pi r\, dr
    = \rho b_0^2 \left(\frac{\pi w_0^2}{4}\right), \label{varI_bulk}
\end{align}
and the estimator returns
\begin{equation}
    \frac{\langle I \rangle^2}{\Var{I}_\mathrm{phys}} = \rho\, \pi w_0^2,
    \label{eq:gaussian_estimator}
\end{equation}
the average number of emitters within the effective focal area
$A_\mathrm{eff} = \pi w_0^2$.
Since $w_0$ can be measured independently, the absolute areal density $\rho$ is
accessible without fabricating discrete ensembles. More generally, the detected
response $h(\mathbf r)$ defines $A_\mathrm{eff}=(\int h\,dA)^2/\int h^2\,dA$.
The planar approximation assumes a sufficiently thin emitter layer. Overlapping
spots share emitters and are correlated; independent sampling requires sufficient
spot separation, or a covariance treatment based on
$\mathrm{Cov}[I(\mathbf x),I(\mathbf x+\mathbf d)]
=\rho\int b(\mathbf r)b(\mathbf r+\mathbf d)\,dA$.

In contrast to the nanopillar case, there is no lateral targeting error: the ensemble
is defined by the beam itself, so repositioning the beam simply selects a new ensemble
rather than misaddressing a fixed one, and the dominant instrumental variance of the
nanopillar geometry is absent.
A residual instrumental variance can arise from axial focus drift, which modifies the
effective spot size and thus the apparent emitter number; in practice this contribution
is small provided the sample surface is flat and the axial position is stable.
For ideal photon counts integrated over a fixed time, shot-noise variance equals
the mean count. For a count rate measured over time $T$, the contribution is
instead $\langle I\rangle/T$; fitted spectral areas require propagation of the
detector noise through the fit. Read noise contributes with an integrating
detector, while laser-power and focus fluctuations can produce multiplicative
noise with either detector architecture. Subtracting detector variance recovers
Eq.~\eqref{eq:gaussian_estimator} only if such gain variations are negligible
or separately treated.
Unlike the nanopillar geometry, this geometry is biased by optical saturation, which
flattens the brightness profile and expands the effective observation area beyond
$\pi w_0^2$; this is treated in Appendix~\ref{app:saturation}.

\subsection{Optical Saturation}
\label{app:saturation}

Many solid-state emitters, including NV centers in diamond and 4H-SiC, exhibit optical
saturation: finite excited-state populations and optical cycling rates cause
the emission rate to plateau at high excitation power. Metastable shelving can
modify this behavior but is not required for saturation.
For a single emitter, this is well described by
\begin{equation}
    b(P) = b_\infty \frac{P/P_\mathrm{sat}}{1 + P/P_\mathrm{sat}},
\end{equation}
where $b_\infty$ is the maximum emission rate and $P_\mathrm{sat}$ is the
saturation power~\cite{PhysRevLett.124.223601}.

For identical saturation responses and uniform excitation within each pillar,
saturation produces a common brightness rescaling that cancels in the moment
ratio. If emitters have different saturation powers, however, low-power
brightness obeys $b_i(P)\simeq b_{\infty,i}P/P_{\mathrm{sat},i}$, so working below
saturation does not remove this heterogeneity. At powers well above every
relevant saturation power the response approaches $b_{\infty,i}$.
A fitted asymptote can remove explicit saturation-power dependence only when
the power range and model constrain it adequately; the sum of emitters with
different saturation powers is not generally a single hyperbola.
In the Gaussian excitation geometry, however, saturation induces a systematic bias.
As excitation power increases, the center of the beam saturates while the edges remain
in the linear regime, flattening the brightness profile relative to the unsaturated
Gaussian assumed above.
This distortion causes the sN\&B estimator to overestimate the emitter density, because
the effective observation area expands beyond $\pi w_0^2$.
For uniform collection and identical saturation responses, substituting the
saturated excitation profile into the Campbell integrals yields
\begin{equation}
    N_\mathrm{sN\&B}(S) = \rho \pi w_0^2\,
    \frac{\left[\ln(1+S)\right]^2}{2\left[\ln(1+S) - \frac{S}{1+S}\right]},
    \label{pl_sat}
\end{equation}
where $S \coloneqq P_0/P_\mathrm{sat}$ is the peak saturation parameter.
Expanding for small $S$,
\begin{equation}
    N_\mathrm{sN\&B}(S) \approx \rho \pi w_0^2
    \left(1 + \frac{S}{3} + \mathcal{O}(S^2)\right),
\end{equation}
showing that the fractional overestimation grows linearly with $S$ at low saturation.
At $S = 0.3$, the emitter density is overestimated by approximately 10\%.
Bulk sN\&B measurements should therefore be performed in the linear regime ($S \ll 1$),
which can be confirmed by verifying that the extracted density is independent of
excitation power.
Where operating at low power is impractical due to insufficient signal, measurements at
multiple excitation powers can be fit to Eq.~\eqref{pl_sat} to extrapolate to $S = 0$.

\subsection{Dynamic Range}

In an ideal shot-noise-limited measurement with a stable detected Gaussian
response, the total-to-physical variance ratio is
\begin{equation}
 R=1+\frac{2}{b_0}=1+\frac{1}{b_\mathrm{eff}},
 \qquad b_\mathrm{eff}=\frac{b_0}{2},
 \label{eq:R_gaussian}
\end{equation}
where brightness is expressed in detected photons per measurement. This follows
directly from Eqs.~\eqref{avgI_bulk} and \eqref{varI_bulk}; $b_\mathrm{eff}$ is the
variance-to-mean brightness, not a spatial average over the infinite plane.
The ratio is independent of density, so the large-occupancy precision scales
approximately as $\sqrt{2/M}\,R$ for $M$ independent samples. There is no
density-dependent ceiling from shot noise alone in this ideal model.

Laser-power fluctuations, axial drift, changes in collection, and detector
nonlinearity can limit the experimental dynamic range. In particular,
multiplicative power fluctuations introduce a term proportional to mean signal
squared with photon-counting as well as integrating detection. Active power
stabilization or a simultaneous power monitor can help characterize this term.
The low-density practical limit depends on signal detectability and obtaining
enough occupied observations.

\section{Variance Budget and Dynamic Range of the Nanopillar Geometry}
\label{app:dynrange}

\begin{figure*}
    \centering
    \includegraphics[width=\textwidth]{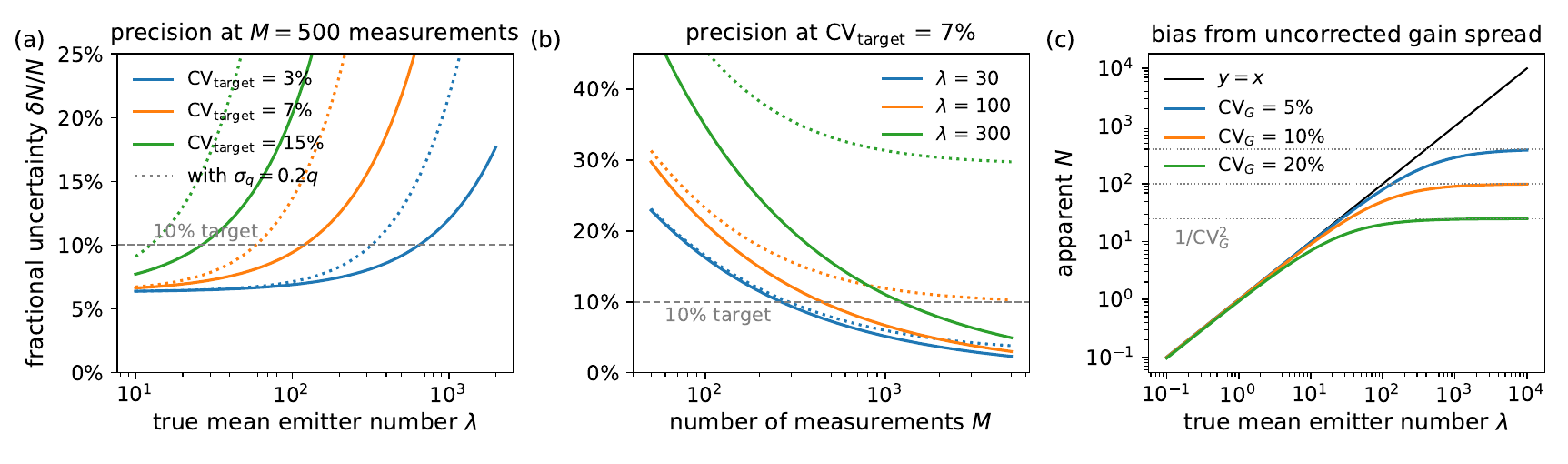}
    \caption{Illustrative precision and gain-bias limits of sN\&B in the nanopillar geometry.
    \textbf{(a)} Fractional uncertainty of the sN\&B estimate after $M = 500$ pillar measurements as a function of the true mean emitter number $\lambda$, for three values of the targeting error.
    Solid curves use the large-occupancy, known-noise approximation [Eq.~\eqref{eq:accuracy_pillar}]; dotted curves additionally include an illustrative $\sigma_q=0.2q$, with $q=\mathrm{CV}_\mathrm{target}^2$ [Eq.~\eqref{eq:calibration_precision}].
    The dashed line marks a 10\% precision target; its intersection with each solid curve gives the maximum emitter number measurable at that alignment precision [Eq.~\eqref{eq:Nmax}].
    \textbf{(b)} The same uncertainty as a function of the measurement budget $M$ at fixed $\mathrm{CV}_\mathrm{target} = 7\%$, for three emitter numbers.
    Solid curves improve as $1/\sqrt{M}$ when calibration is known; dotted curves approach a floor from the same fixed illustrative calibration uncertainty.
    \textbf{(c)} Bias from uncorrected ensemble-to-ensemble gain variation: apparent emitter number $N_\mathrm{sN\&B}$ versus true $\lambda$ in the presence of a static gain spread $\mathrm{CV}_G$.
    The estimate saturates at $1/\mathrm{CV}_G^2$ (dotted asymptotes) [Eq.~\eqref{eq:gain_ceiling}] and always lies at or below the true value (solid line, $y = x$).}
    \label{fig:accuracy}
\end{figure*}

Let the physical pillar brightness be $S=\sum_i b_i$, and write the measured
brightness as $I=GS+\epsilon$. Assume $G$ is independent of $S$, with
$\langle G\rangle=1$ and $q=\mathrm{CV}_\mathrm{target}^2$, and $\epsilon$ has
conditional zero mean and average variance $\sigma^2_\mathrm{det}$.
At fixed pillar brightness the targeting contribution is
\begin{equation}
 \Var{GS\mid S}=qS^2.
 \label{eq:target}
\end{equation}
Averaging over pillars therefore gives $q\langle S^2\rangle$, not just
$q\langle S\rangle^2$. The total variance is
\begin{align}
 \Var{I}&=(1+q)\Var{S}+q\langle S\rangle^2+\sigma^2_\mathrm{det} \\
 &=(1+q)\lambda\mu_b^2(1+\mathrm{CV}_b^2)
   +q\langle I\rangle^2+\sigma^2_\mathrm{det}.
 \label{eq:var_pillar}
\end{align}
This includes the product of gain variance and physical brightness variance,
consistent with the static-gain model in Sec.~\ref{sec:gain-ceiling}.
The population estimator corrected for instrumental noise is consequently
\begin{equation}
 \frac{(1+q)\langle I\rangle^2}
 {\Var{I}-q\langle I\rangle^2-\sigma^2_\mathrm{det}}
 =\frac{\lambda}{1+\mathrm{CV}_b^2}.
 \label{eq:pillar_estimator}
\end{equation}
The identity assumes the correct noise parameters; estimating them adds
uncertainty, which becomes large when the corrected variance is small.
Measured repeat variance includes detector noise and drift as well as targeting;
Appendix~\ref{app:sic-noise} describes their provisional separation for SiC.

For a precision estimate, consider identical-brightness emitters, negligible
additive detector noise, one independent visit per pillar, and a known $q$.
Define the ratio to the gain-scaled physical variance as
\begin{equation}
 R=\frac{\Var{I}}{(1+q)\lambda\mu_b^2}
   =1+\frac{q\lambda}{1+q}.
 \label{eq:R_pillar}
\end{equation}
At sufficiently large occupancy for an approximately Gaussian brightness
histogram, and with sample-variance uncertainty dominating, the fractional
statistical uncertainty is approximately
\begin{equation}
 \frac{\delta N}{N}\simeq\sqrt{\frac{2}{M}}R
 \simeq\sqrt{\frac{2}{M}}\frac{q\lambda}{1+q},
 \label{eq:accuracy_pillar}
\end{equation}
where the second expression requires $q\lambda/(1+q)\gg1$.
This is not a low-occupancy precision formula: even without noise, retaining
the Poisson fluctuations and covariance of the sample mean and variance gives
$\mathrm{Var}(\widehat N)/\lambda^2\simeq(2+1/\lambda)/M$ by the delta method.

In the targeting-dominated regime the measurement requirement for fractional
precision $\delta$ is approximately
\begin{equation}
 M\gtrsim2\left[\frac{q\lambda}{(1+q)\delta}\right]^2.
 \label{eq:Mrequired}
\end{equation}
Using the full first approximation of Eq.~\eqref{eq:accuracy_pillar}, a fixed
budget gives
\begin{equation}
 \lambda_\mathrm{max}\simeq\frac{1+q}{q}
 \left(\delta\sqrt{\frac{M_\mathrm{max}}{2}}-1\right),
 \label{eq:Nmax}
\end{equation}
provided the target precision exceeds the large-occupancy sampling floor.
These expressions describe the one-visit protocol with known noise;
calibration uncertainty and repeated visits change them, as discussed below.

If $q$ is estimated independently with standard uncertainty $\sigma_q$,
linear error propagation for identical-brightness emitters adds approximately
\begin{equation}
 \left(\frac{\delta N}{N}\right)^2\simeq\frac{2R^2}{M}
  +\left(\frac{1+\lambda}{1+q}\sigma_q\right)^2.
 \label{eq:calibration_precision}
\end{equation}
A fixed reference-calibration budget therefore leaves an uncertainty that does
not vanish as additional population pillars are measured. Detector-variance
calibration would contribute another term. Figure~\ref{fig:accuracy} illustrates
both known-$q$ precision and a specified illustrative calibration uncertainty;
it does not use the SiC reference controls as an exact targeting calibration.
Repeated independent realignments per pillar can reduce their contribution to
the averaged brightness, whereas static gain variation remains. Accordingly,
the measurement allocation between new pillars, revisits, and reference controls
is part of the practical dynamic-range problem.

\section{Brightness-Only Occupancy Assignment and the In-Situ $\mathrm{CV}_b$ Calibration}
\label{app:mixture}

The brightness-only measurement in Sec.~\ref{sec:diamond-results}
(Fig.~\ref{fig:hist}) estimates occupancy and provides a model-dependent
calibration of the brightness dispersion, with no per-pillar ODMR input.
The one step that requires care is assigning occupancy --- deciding which pillars are
empty --- from the brightness data, since Eqs.~\eqref{eq:lambda_empty} and
\eqref{eq:cvb_bootstrap} both depend on the empty fraction.
We describe that assignment here.

For each pillar of the 310~nm array we recorded a power-dependent saturation curve and
fit it to $I(P) = I_\infty\, P/(P + P_\mathrm{sat}) + c_\mathrm{bg}\,P$, a saturating
emitter term plus a linear background from scattered laser light and autofluorescence.
Rather than threshold on the fitted amplitude $I_\infty$, which is noisy for dim
pillars, we classify on the saturable fraction
\begin{equation}
    f_\mathrm{sat} = \frac{I_\infty\, P_\mathrm{max}/(P_\mathrm{max} + P_\mathrm{sat})}
                          {I_\infty\, P_\mathrm{max}/(P_\mathrm{max} + P_\mathrm{sat})
                           + c_\mathrm{bg}\, P_\mathrm{max}},
\end{equation}
the share of the signal at the highest power that comes from the saturating term.
An occupied pillar saturates and has $f_\mathrm{sat} \to 1$; a pillar containing only
background rises linearly and has $f_\mathrm{sat} \to 0$.
A shared $P_\mathrm{sat}$ is taken from the brightest 30\% of pillars, whose curves are
best determined; with $P_\mathrm{sat}$ fixed the fit is linear in $(I_\infty,
c_\mathrm{bg})$ and stable for every pillar.

\begin{figure}
    \centering
    \includegraphics[width=0.85\linewidth]{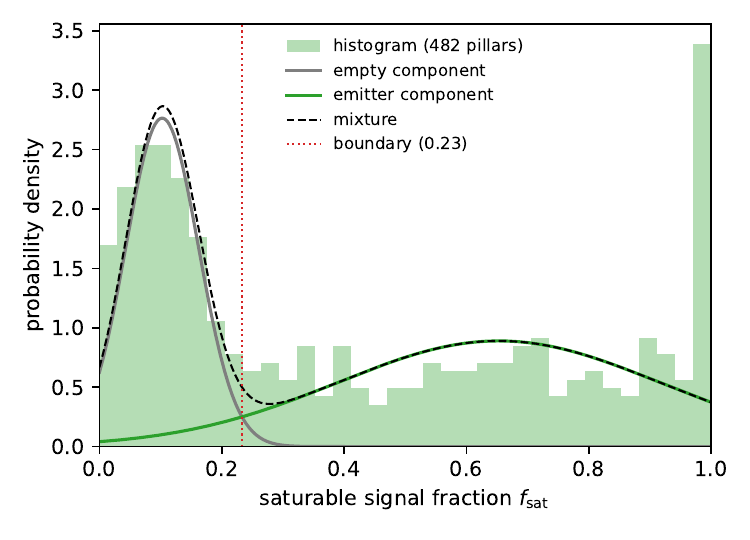}
    \caption{Brightness-only occupancy assignment for the 310~nm diamond array
    (482 pillars).
    Histogram of the saturable fraction $f_\mathrm{sat}$ with the two-component Gaussian
    mixture fit by expectation--maximization: an empty component (gray) and an emitter
    component (green).
    The dotted line marks the equal-density boundary ($f_\mathrm{sat} = 0.23$) used to
    assign occupancy.
    This model serves only to classify each pillar as occupied or empty, so the
    mismatch between the fitted density and the histogram near $f_\mathrm{sat} = 1$
    has no effect on the analysis.}
    \label{fig:mixture}
\end{figure}

The distribution of $f_\mathrm{sat}$ over all pillars is bimodal
(Fig.~\ref{fig:mixture}): a narrow peak near zero (background) and a broad hump at high
$f_\mathrm{sat}$ (emitters).
We fit it with a two-component Gaussian mixture by expectation--maximization~\cite{Dempster1977}, again using
only the brightness data.
Each pillar receives a probability of hosting an emitter, and the natural occupancy
boundary is the equal-density crossing of the two components (the Bayes-optimal cut),
which for this array falls at $f_\mathrm{sat} = 0.23$.
The empty fraction that follows gives $N_\mathrm{empty} = 0.83$ through
Eq.~\eqref{eq:lambda_empty}, and combined with the raw moment estimate
$N_\mathrm{sN\&B} = 0.65$ the in-situ calibration of Eq.~\eqref{eq:cvb_bootstrap}
returns the occupancy-based brightness calibration discussed in
Sec.~\ref{sec:diamond-results}.

\section{Multiple-Defect Formation per Implanted Ion}
\label{app:multiplicity}

Poisson-distributed ion implantation need not produce Poisson-distributed defect
counts if one ion can generate several defects. To see the effect this has on
sN\&B, let $N_\mathrm{ion}$ be the number of implanted ions per ensemble,
drawn from a Poisson distribution with mean $\lambda_\mathrm{ion}$. As in
Sec.~\ref{sec:snb}, $N$ denotes the defect count and $\lambda=\langle N\rangle$
its mean.
Assume that all defects produced by a given ion contribute to the same ensemble,
with identical apparent brightness $b$ per defect and negligible measurement
noise, so that $I=bN$.

If every ion produces exactly $k\geq1$ defects, then
$N=kN_\mathrm{ion}$ and $\lambda=k\lambda_\mathrm{ion}$.
Each ion contributes brightness $kb$, so applying Eq.~\eqref{eq:core} to the
Poisson ion count gives
\begin{equation}
    N_\mathrm{sN\&B}
    =\lambda_\mathrm{ion}=\frac{\lambda}{k}.
    \label{eq:fixed_multiplicity}
\end{equation}
At fixed ion dose, changing $k$ rescales every ensemble's brightness by the
same factor and leaves the estimator unchanged. It returns the mean ion
count, underestimating the mean defect count when $k>1$.

Now let the number of defects produced by ion $j$ be a random nonnegative
integer $K_j$, with mean $\mu_K>0$ and variance $\sigma_K^2$. Assume that the
$K_j$ are identically distributed, mutually independent, and independent of
$N_\mathrm{ion}$. The mean defect count is then
$\lambda=\lambda_\mathrm{ion}\mu_K$. The brightness sum
$I=\sum_{j=1}^{N_\mathrm{ion}}bK_j$ has the same compound-Poisson form as in
Sec.~\ref{sec:cvb-correction}: each ion contributes brightness $bK_j$, with
mean $b\mu_K$ and variance $b^2\sigma_K^2$.
Writing $\mathrm{CV}_K\coloneqq\sigma_K/\mu_K$, Eq.~\eqref{eq:het_estimator}
therefore gives
\begin{equation}
    N_\mathrm{sN\&B}
    =\frac{\lambda_\mathrm{ion}}{1+\mathrm{CV}_K^2}
    =\frac{\lambda}{\mu_K(1+\mathrm{CV}_K^2)}.
    \label{eq:variable_multiplicity}
\end{equation}
Variation in multiplicity therefore acts like brightness dispersion between
groups of defects, reducing the estimator below $\lambda_\mathrm{ion}$. Correcting this dispersion
alone would recover the mean ion count; recovering $\lambda$ also requires
$\mu_K$. The model permits ions that produce no defects. In the special case
$K\in\{0,1\}$, independent conversion simply thins the Poisson ion population,
and Eq.~\eqref{eq:variable_multiplicity} returns the true mean defect count
$\lambda$.

For optically defined ensembles, the estimator relations extend to spatially
Poisson-distributed ions when defects from each ion share approximately the
same optical weight, with $\lambda_\mathrm{ion}$ interpreted as the mean ion
number in the effective observation area. Spatial redistribution that changes
these weights or splits a group between ensembles requires a more detailed model.

\section{Bias of sN\&B Under Single-Emitter Optical Selection}
\label{app:selection}

Section~\ref{sec:diamond-results} proposes that in the largest pillars the confocal
measurement sometimes collects light from only a single in-focus emitter.
Here we compute the effect of this selection on the estimator in the limiting case.
Let each occupied pillar ($N \geq 1$) return the brightness of one emitter, $I = b$
with mean $\mu_b$ and coefficient of variation $\mathrm{CV}_b$, and let empty pillars
return $I = 0$.
For Poisson-distributed $N$ the occupied fraction is $p = 1 - e^{-\lambda}$, and the
intensity moments become
\begin{align}
    \langle I \rangle &= p\,\mu_b, \\
    \Var{I} &= p\,\mu_b^2\left(1 + \mathrm{CV}_b^2\right) - p^2\mu_b^2.
\end{align}
Inserting these moments into the $\mathrm{CV}_b$-corrected estimator
$(1+\mathrm{CV}_b^2)\,\langle I \rangle^2/\Var{I}$ gives
\begin{equation}
    N_\mathrm{sN\&B} =
    \frac{(1+\mathrm{CV}_b^2)\,p}{1 + \mathrm{CV}_b^2 - p},
    \label{eq:selection_ceiling}
\end{equation}
which depends on the true $\lambda$ only through the occupied fraction $p$.
For the 510~nm array ($p = 0.88$, $\mathrm{CV}_b = 0.55$),
Eq.~\eqref{eq:selection_ceiling} evaluates to 2.7.
This example violates the additive-signal premise of the conditional lower-bound
argument: it replaces an intensity sum by a single draw. The estimator still
depends on true $\lambda$ through $p=1-e^{-\lambda}$; for nonzero $\mathrm{CV}_b$
it approaches $(1+\mathrm{CV}_b^2)/\mathrm{CV}_b^2$ as $\lambda$ grows.
Thus selection can overcount at some occupancies and undercount at sufficiently
large occupancies. Partial selection requires a model of how each
emitter's collected brightness depends on position, occupancy, and the alignment
procedure.

\section{Bias from Spectrally Overlapping Background}
\label{app:snspd-fail}

Suppose the measured band contains target emitters and a background population,
with $I=b_tN_t+b_\mathrm{bg}N_\mathrm{bg}$. As an illustrative model, assume
independent Poisson counts with means $\lambda_t$ and $\lambda_\mathrm{bg}$.
Different defect species need not be independent in an implanted sample;
shared formation or charge-state processes can violate this assumption.
Under the independent model,
\begin{align}
 \langle I\rangle&=b_t\lambda_t+b_\mathrm{bg}\lambda_\mathrm{bg}, \\
 \Var{I}&=b_t^2\lambda_t+b_\mathrm{bg}^2\lambda_\mathrm{bg},
\end{align}
and the apparent count is
\begin{equation}
 N_\mathrm{app}=\frac{(b_t\lambda_t+b_\mathrm{bg}\lambda_\mathrm{bg})^2}
 {b_t^2\lambda_t+b_\mathrm{bg}^2\lambda_\mathrm{bg}}.
 \label{eq:lambda_app_mixed}
\end{equation}
Correlated populations add $2b_tb_\mathrm{bg}\mathrm{Cov}(N_t,N_\mathrm{bg})$
to the variance. The apparent count generally differs from the target count
and cannot identify it without additional information.

Recovering $N_\mathrm{app}\simeq\lambda_t$ requires background contributions
negligible in both the mean and variance: $b_\mathrm{bg}\lambda_\mathrm{bg}
\ll b_t\lambda_t$ and $b_\mathrm{bg}^2\lambda_\mathrm{bg}\ll b_t^2\lambda_t$.
Conversely, background dominance in both moments gives
$N_\mathrm{app}\simeq\lambda_\mathrm{bg}$. A rare bright contaminant can dominate
the variance without dominating the mean, so comparing mean signals alone is
insufficient.

This bias does not imply intrinsic run-to-run instability. With fixed model
parameters, repeated measurements converge to a stable apparent count. Changes
in the mean populations, relative brightnesses, or spectral selection can change
that count, but random Poisson counts do not themselves imply changing Poisson
means. Contamination also need not destroy linear area scaling. If
$\lambda_t=\rho_tA$ and $\lambda_\mathrm{bg}=\rho_\mathrm{bg}A$, then
\begin{equation}
 N_\mathrm{app}=A\frac{(b_t\rho_t+b_\mathrm{bg}\rho_\mathrm{bg})^2}
 {b_t^2\rho_t+b_\mathrm{bg}^2\rho_\mathrm{bg}},
\end{equation}
which is linear in area despite the bias.

The practical requirement is sufficient spectral discrimination or independent
background characterization. A spectrograph array, a scanning monochromator
with a photon counter, or suitable spectral channels can provide that
information. The spectrally fitted SiC observable is intended to remove the
smooth overlapping background; uncertainty and mismatch in that fit must still
be considered. A clean broadband window can also be used when contributions
from competing populations are negligible in both moments.

\section{SiC Measurement-Noise Correction and Uncertainty}
\label{app:sic-noise}

Instrumental noise is estimated from spectral-fit uncertainties and five
repeated visits to each of three reference pillars per diameter. For reference
pillar $j$, let $s_j^2$ be its repeat variance, $\bar I_j$ its mean, and
$\overline{u_j^2}$ its mean squared spectral-fit standard error. The residual
relative measurement variance is estimated as
\begin{equation}
 q=\max\!\left[0,\frac{1}{3}\sum_{j=1}^{3}
 \frac{s_j^2-\overline{u_j^2}}{\bar I_j^2}\right].
 \label{eq:sic_q}
\end{equation}
Subtracting the fit-noise contribution here avoids counting it twice.
The estimates are $q=0.00494$, $0.000309$, $0$, $0.000115$, and $0.000593$
for 300--700~nm, respectively; a zero estimate indicates unresolved excess
noise rather than establishing its absence.

Writing the measured relative brightness variance as $r=s_I^2/\bar I^2$ and
the relative fit-noise contribution as $e=\overline{u^2}/\bar I^2$, the
noise-corrected sN\&B estimator is
\begin{equation}
 N_\mathrm{sN\&B}=\frac{1+q}{r-e-q}.
 \label{eq:sic_noise}
\end{equation}
This expression assumes independent multiplicative residual noise and additive
fit noise; the factor $1+q$ follows from the gain-variance identity in
Appendix~\ref{app:dynrange}. The correction treats fitted covariance estimates
as detector-noise variances and assumes the reference noise represents the
population measurements at the same diameter.

Nominal 68\% intervals use 10000 bootstrap replicates, propagating population
sampling and reference-calibration uncertainty. Basic-bootstrap intervals are
constructed in inverse-count space before inversion, retaining nonpositive
corrected-variance draws. The intervals remain approximate because the
reference sample is small; model-based simulations showed that their coverage
can fall below the nominal level. They do not include uncertainty in the
spectral-fit noise model.

\bibliography{ref}

\end{document}